\pdfoutput=1
\documentclass[11pt,final]{article}

\usepackage{workingPaper}

\usepackage{amsmath}
\usepackage{amsthm}
\usepackage{amssymb}
\usepackage{booktabs}
\usepackage{tabularx}
\usepackage{graphicx}
\usepackage{bookmark}
\hypersetup{%
  pdftitle  = {PropAMMs: Liquidity Innovation and the Reincarnation of the Sandwich Attack},
  pdfauthor = {Ariah Klages-Mundt, Zhimeng Yang},
}

\newtheorem{proposition}{Proposition}
\newtheorem{corollary}{Corollary}

\title{PropAMMs: Liquidity Innovation and the Reincarnation of the Sandwich Attack}

\author{Ariah Klages-Mundt\thanks{Researcher at FTL Labs.} \qquad Zhimeng Yang\thanks{Independent researcher.}}

\date{December 2026}

\begin{document}

\maketitle

\begin{abstract}
PropAMMs (proprietary automated market makers) can quote tighter spreads by screening trades against stale prices, which can lead to more efficient onchain liquidity. However, that same pricing mechanism can be abused to spoof attractive simulated quotes while delivering less during execution. We model which orders reach the posted price and how much a venue can withhold once a trader or swap aggregator commits to a route. Going beyond quote-to-fill degradation in prior work, we characterize split-route slippage extraction, where a venue spoofs quotes to win a minority share of a larger swap and changes that small leg mid-execution to extract the entire order's slippage tolerance. This works because swap routers typically check slippage only on total output, recreating a sandwich attack from inside the swap. We show why positive markouts alone cannot distinguish better liquidity from extraction, and why venues quoting below cost can prefer small shares over the full trade. Tests across six aggregator families on Ethereum and Solana confirm this router exposure, while Ethereum and Base quote replays and live swaps document simulation-dependent pricing and severe small-leg shortfalls. Routers can close this gap by enforcing per-leg minimum outputs tied to committed quotes, limiting what any venue can withhold even when other legs vary.
\end{abstract}

\section{Introduction}\label{sec:intro}

Proprietary automated market makers (propAMMs) depart from passive constant-function market makers (CFMMs)~\cite{werner2022sok} by actively managing their quotes using external prices and their own inventory. That flexibility can lead to more efficient onchain liquidity: a venue that updates stale prices in time faces less adverse selection and can quote tighter spreads. However, the same execution-time pricing discretion can be abused. After a trader or swap aggregator commits to a route, a venue can change its terms mid-execution and deliver much less than it quoted while the router still accepts the trade.

To see how active pricing can improve efficiency, consider a venue offering to sell an asset just before its market price rises. A trader who sees the price move first can buy at the old, stale offer. That opportunity attracts orders precisely when selling at the posted price is costly for the market maker. A passive pool must absorb those losses and widen its spread to cover them. A propAMM that refreshes its quote in time avoids part of this adverse-selection cost and can pass some of the savings on to traders through a narrower bid-ask spread.

Venues implement active pricing in several ways across blockchains. On Solana, short block times and inexpensive state updates allow frequent quote changes. On chains using the Ethereum Virtual Machine (EVM), an operator can publish price updates or use a \emph{hook} (a contract called as part of a swap) to set fees dynamically. A pool funded by outside liquidity providers (LPs) can also give an operator similar pricing discretion through a hook or a \emph{rate provider} (a contract that supplies a price input to the pool). We distinguish these programmable pools from single-maker propAMMs because the party setting prices and the party bearing the resulting gains or losses can differ.

Recent evidence highlights both sides of this mechanism. Solmaz, Heimbach, and Milionis~\cite{solmaz2026active} document narrower spreads on a retail-flow proxy across Solana, Base, and Monad, along with positive two-second markouts for propAMMs on Solana and Base. Here a \emph{markout} values a trade from the maker's side against a later reference price, so the maker gains if it bought below that price or sold above it. At the same time, practitioner audits document attractive simulated quotes followed by poor fills across propAMMs, dynamic-fee pools, and Uniswap v4 hooks~\cite{0x2026a,0x2026b,enso2026a,enso2026b}. While these studies and audits document quote-to-fill gaps, they do not examine how split routing amplifies shortfalls on small legs, enabling proportionally much larger single-leg attacks. Together, these observations raise two questions. First, how can an active venue give traders tighter spreads while still earning a positive expected markout? Second, once a trader commits to a route, how much output can a venue withhold during execution, and how can routers protect against it?

To answer these questions, we separate out (1) which orders reach a venue at its posted price from (2) the terms on which it settles a routed trade. In a one-period Glosten--Milgrom pricing model~\cite{glosten1985bid}, screening out a fraction of informed orders against stale prices lowers the share of informed traders among completed fills. That cost saving lets an active venue quote tighter spreads than a passive pool while keeping part of the difference as a positive expected markout. Yet a venue that withholds part of its quoted output during execution also earns a positive markout. Observed margins alone therefore cannot distinguish genuine liquidity improvement from execution-time extraction: telling the two apart requires looking at both which orders get filled and how fills compare with their quotes.

On the execution side, consider a trader routing a swap through an aggregator. The trader specifies an input amount, and the aggregator collects quotes and often splits the order across several venues; each venue's portion is a \emph{leg}. The router executes these legs subject to a slippage tolerance on the order's \emph{total} output, rather than checking each leg individually.

\begin{figure}[tbp]
\caption{A 1\% aggregate tolerance permits a 50\% shortfall on a leg representing 2\% of quoted output when companion legs fill at quote. All amounts are in the final output token.}
\label{fig:split-route}
\centering\vspace{4pt}
\includegraphics[width=0.92\textwidth]{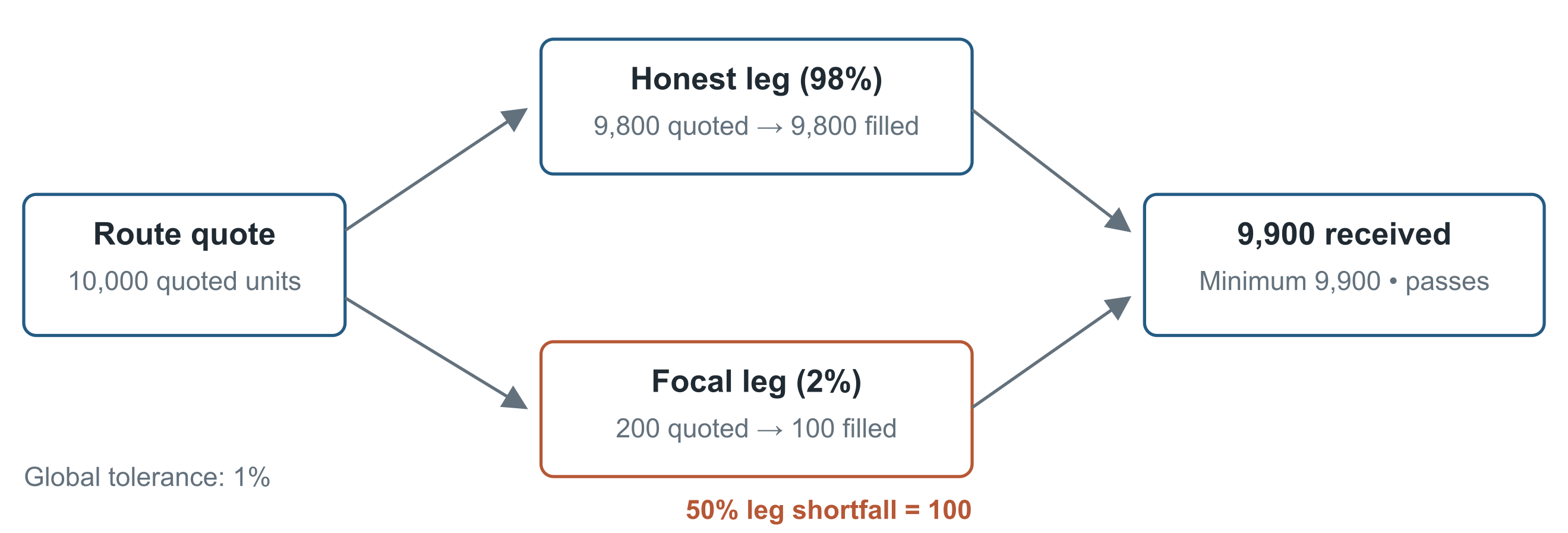}
\vspace{2pt}
\end{figure}

A simple example shows why this creates a loophole. Suppose the legs of a split order quote 10,000 units of the output token in total, and the trader sets a 1\% slippage tolerance, so the router requires at least 9,900 units. One leg quotes and delivers 9,800 units. A second, small leg quotes 200 units (2\% of the order) but delivers only 100. The trader receives 9,900 units in total, so the swap succeeds. Yet those 100 missing units are 1\% of the full route and 50\% of the smaller leg. Figure~\ref{fig:split-route} illustrates why the denominator matters: the smaller a venue's share of a split order, the larger the percentage shortfall it can inflict on its own leg without tripping the router's check.

We call this mechanism \emph{split-route slippage extraction}, and we derive a sharp bound on how much a single leg can withhold under route-level and per-leg checks. We show how this mechanism often plays into the optimal response of the propAMM in the model, both when the propAMM is solely a spoofing engine and also when the propAMM is a legitimate market maker with an edge that can otherwise improve efficiency.

The bound also reveals a counterintuitive incentive for venues that spoof quotes below cost to attract orders (loss leaders). Once a venue's share can capture the entire order's slippage tolerance, taking more volume adds losses without letting it extract any more slippage. A loss-leading venue can therefore prefer a small share of a large order over filling the entire trade. If a venue instead fixes its shortfall above the route's tolerance in advance, larger allocations can cause the whole swap to revert.

The split-route extraction mechanism recreates a sandwich attack in effect from inside the swap. In a classical sandwich attack, an external searcher captures part of the trader's slippage tolerance by trading around the victim's transaction. Here, a venue with pricing discretion at execution time captures the same slippage tolerance directly as the counterparty to the routed swap. In both cases, measuring the trader's actual economic loss requires knowing what another feasible route would have delivered, and measuring the operator's profit requires accounting for its costs.

We test this mechanism experimentally and examine how it appears in live markets. We run controlled tests across eight deployed-router configurations spanning six major aggregator families on Ethereum and Solana (alongside two controls), confirming that paths without per-leg checks allow a small leg to take the full route tolerance (see the repository for our experimental results in~\cite{archive2026}). Live Ethereum split routes in our sample likewise rarely set per-leg minimums. Using historical quote replays on Ethereum and Base, we document pools returning worse prices at execution than during simulation and measure how quoting assumptions and companion fills affect inferred tolerances. Under our benchmark assumptions, small-leg shortfalls in selected trades reach up to 9.5 times the implied route tolerance. Two live Base swaps let us compare realized prices inside the same order without quoting assumptions (the reader can view these specific transactions in~\cite{basetxs2026}). In one trade, a small propAMM leg delivers nearly 89\% less output per unit of input than other venues filling the same swap.

Finally, we analyze router defenses: enforcing a minimum output on each leg tied to its committed quote limits what any venue can withhold even when other legs vary. Pairing per-leg checks with atomic fallback routing lets routers turn to backup venues when a leg underdelivers, though it can revert splits where other legs would have offset a small shortfall.

The rest of the paper proceeds as follows. Section~\ref{sec:pricing} models how screening informed trades against stale prices lowers break-even spreads and lets active venues earn positive markouts. Section~\ref{sec:split-route} derives the split-route execution bound and compares venue incentives under adjustable and fixed shortfalls. Section~\ref{sec:router-design} analyzes router safeguards and how aggregators can tell legitimate repricing apart from hold-up. Sections~\ref{sec:empirical-context} and~\ref{sec:experiments} present our evidence on simulation-dependent pricing, controlled router tests, and historical onchain transactions. Section~\ref{sec:summary} recaps our main results and discusses implications for market design.

\subsection{Related work}\label{sec:related}

Our framework sits at the intersection of traditional market microstructure, decentralized market design, MEV, and smart-contract security.

\paragraph{Microstructure, last look, and hold-up}
Classical microstructure models derive bid-ask spreads from adverse selection against informed traders~\cite{glosten1985bid} and analyze monopolist specialists~\cite{glosten1989insider}. Our Section~\ref{sec:pricing} screening benchmark modifies base-quote fill composition inside that framework, connecting active onchain market making directly to stale-quote sniping and ``last look'' execution in electronic and FX markets~\cite{budish2015high,cartea2019lastlook,cartea2021shadow,foucault2017toxic,oomen2017lastlook}. In contrast, our split-route execution bound in Section~\ref{sec:split-route} relies purely on router settlement constraints, with the conditional base margin entering only when we ask which order share a venue prefers. The underlying extraction mechanism adapts the contract-theory hold-up problem of Klein, Crawford, and Alchian~\cite{klein1978vertical} to a distinctly onchain routing environment, where publicly viewable atomic split routes bundle independent venues under one shared slippage check.

\paragraph{Decentralized market design and routing}
Recent work on decentralized exchanges studies CFMM primitives and execution risks~\cite{werner2022sok}, passive and concentrated liquidity~\cite{aoyagi2020liquidity,capponi2025liquidity,hasbrouck2026concentrated,lehar2025decentralized}, and loss-versus-rebalancing alongside fee design~\cite{milionis2022lvr,milionis2024fees}. Other active designs explore auctions~\cite{adams2025amamm}, data-driven market making~\cite{nadkarni2024zeroswap}, and oracle-parametrized curves~\cite{amini2026oracle}. On the execution side, Angeris et al.~\cite{angeris2022optimal} formalize optimal split routing taking each venue's liquidity schedule as fixed. Our paper examines the complementary problem: what happens when a programmable venue can alter its execution terms \emph{after} the router splits the order? As noted above, recent empirical studies of propAMMs~\cite{solmaz2026active} and practitioner audits~\cite{0x2026a,0x2026b,enso2026a,enso2026b} document tighter spreads, positive markouts, and quote-to-fill degradation, yet do not examine how split routing amplifies small-leg shortfalls into proportionally larger attacks.

\paragraph{Sandwich attacks and smart-contract honeypots}
Classical MEV studies model sandwich attacks by external searchers who reorder transactions around a victim to capture the trader's slippage allowance~\cite{daian2020flash,heimbach2022sandwich,zhou2021high}. Split-route slippage extraction draws from the exact same slippage budget, except the counterparty captures it inside the routed swap through post-routing hold-up without competing for external transaction ordering. Simulation-dependent pricing (such as origin-gated rate providers) also connects to work on smart-contract honeypots~\cite{torres2019honeypots}. Unlike classic honeypots that trap user funds outright, however, the swaps we study settle normally and clear the router's aggregate check even when one leg delivers far less than simulated.

\section{Stale-Flow Avoidance and Competitive Pricing}\label{sec:pricing}

Before turning to split-route extraction, we model the benign side of active pricing: how a propAMM can offer traders tighter spreads than a passive pool while still earning a positive expected markout. We adapt a standard one-period Glosten--Milgrom benchmark~\cite{glosten1985bid} to isolate the effect of screening out trades against stale quotes.

\subsection{Who trades at the posted price?}\label{sec:who-trades}

Consider a single pricing interval for a risky asset, priced in units of a second asset (the num\'eraire) with an initial expected value of one. Before the venue updates its quotes, the asset's fundamental value $V$ moves to either $1-v$ or $1+v$ with equal probability, where $0<v<1$. Until it refreshes, the venue offers to buy one unit at $1-s$ and sell one unit at $1+s$, with $0\le s<v$ (so informed traders still profit by trading against a stale quote). We call these posted offers the venue's \emph{base quotes}, and $s$ is the \emph{half-spread} (the distance between either quote and the initial midpoint).

Each arriving trader is \emph{informed} (meaning they have better pricing information) with probability $\alpha\in(0,1)$, independently of $V$; otherwise, the traders are uninformed and seek to trade at the market price. Informed traders observe $V$ before trading, so they buy when $V=1+v$ and sell when $V=1-v$. Uninformed traders do not observe $V$ and buy or sell with equal probability. A passive venue fills every arriving order at its base quote. In contrast, an active venue fills all uninformed arrivals at its base quote but screens out a fraction $\gamma\in[0,1]$ of informed arrivals in each state. To compare the two cleanly, we assume both venues face the same initial arriving population.

In practice, an active venue can screen an informed order in several ways: by refreshing its quote before the order lands, raising a dynamic fee, or declining the trade. A refreshed order may still fill at the updated price, and a declined order may route to another venue. Here we count only trades that execute at the posted base quote. In this setup, $\alpha$ describes the arriving population, while $\gamma$ measures how effectively the venue prevents informed traders from picking off its stale quote holding that population fixed.

Table~\ref{tab:notation} collects the notation for both the pricing model in this section and the split-execution model in Section~\ref{sec:split-route}. Note that the two models use different units to match their settings. Section~\ref{sec:pricing} prices one unit of the risky asset in the num\'eraire, whereas Section~\ref{sec:split-route} counts output tokens delivered to the trader, matching how onchain routers check slippage. We also introduce separate symbols for quantities such as total received output $R$ and the terminal minimum $L$, even though they reduce to algebraic functions of $Y_q$, $\tau$, and $D_k$ in Section~\ref{sec:split-route}. In the empirical analysis (Sections~\ref{sec:empirical-context} and~\ref{sec:experiments}), the direction of inference reverses: $R$ and $L$ are directly observable onchain, whereas private quotes and tolerances must be inferred (or set aside). Establishing this notation upfront keeps our theoretical and empirical sections parallel throughout.

\begin{table}[tbp]
\caption{Pricing and execution notation. Section~\ref{sec:reconstructions} uses hats for quantities inferred from a replay and states the assumptions needed for each inference.}
\label{tab:notation}
\centering\small\renewcommand{\arraystretch}{1.15}\vspace{3pt}
\begin{tabularx}{\textwidth}{>{\raggedright\arraybackslash}p{0.24\textwidth}X}
\textbf{Symbol} & \textbf{Meaning} \\
\midrule
\textbf{Pricing (Section~\ref{sec:pricing})} & \textbf{One unit of the risky asset per fill} \\
$V$, $v$ & Fundamental value and size of its move above or below one \\
$\alpha$, $p$ & Informed shares among arrivals and among base-quote fills, respectively \\
$\gamma$ & Fraction of informed arrivals that avoid execution at the stale quote \\
$s$, $s^*(\gamma)$ & Posted half-spread and half-spread that breaks even on base-quote fills \\
$s_0=\alpha v$, $s_q$ & Passive break-even half-spread on the original population and active venue's advertised half-spread \\
$M(\gamma,s)$ & Venue's expected gross markout per unit filled at its base quote \\
\midrule
\textbf{Split execution (Section~\ref{sec:split-route})} & \textbf{Leg outputs measured in the same final token} \\
$Y_q$, $Y_{k,q}$ & Total quoted output and quoted output of the leg under study (leg $k$) \\
$R$, $L$ & Total output received by the trader and minimum output required to settle \\
$\lambda=Y_{k,q}/Y_q$ & Leg $k$'s share of quoted \textbf{output} \\
$w=Q_k/Q$ & Leg $k$'s share of \textbf{input}, where $Q_k$ of the order's total input $Q$ goes to this leg \\
$\tau$, $\theta$ & Maximum proportional shortfall the router permits on the whole route and on one leg, respectively \\
$m$, $D_k=mY_{k,q}$ & Fraction of leg $k$'s quote missing at settlement and the corresponding number of output tokens \\
$d$ & Proportional shortfall a venue fixes in advance in Section~\ref{sec:fixed-shortfall} \\
$C$ & Other legs' combined output above or below quote, positive when they deliver more \\
$b$, $\Pi(\lambda)$ & Base margin per quoted output unit and venue's gross payoff at allocation $\lambda$, both valued in the output token \\
\end{tabularx}
\vspace{2pt}
\end{table}

\subsection{How screening changes the break-even spread}\label{sec:screening}

In a passive venue, the informed share of completed fills is simply the arriving share $\alpha$. Screening changes that composition: a mass $\alpha(1-\gamma)$ of informed orders and $1-\alpha$ of uninformed orders still trade at the posted base quote, giving a total fill mass of $1-\alpha+\alpha(1-\gamma)=1-\alpha\gamma$. The informed share among completed base-quote fills therefore drops from $\alpha$ to

\[
p=\Pr(\mathrm{informed}\mid\mathrm{base\ quote\ fill})
=\frac{\alpha(1-\gamma)}{1-\alpha\gamma}.
\]

To see this concretely, consider 100 arriving orders split evenly between informed and uninformed traders ($\alpha=0.5$). Screening out half of the informed orders ($\gamma=0.5$) leaves 25 informed fills and 50 uninformed fills, lowering the informed share among fills from one-half to one-third.

\begin{proposition}[Break-even spread and markout]\label{prop:break-even}

When an uninformed trader buys at the ask $1+s$, the asset is worth $1$ in expectation, so the venue earns $s$ on average. When an informed trader buys at the same ask, the asset is worth $1+v$, so the venue loses $v-s$ (earning $s-v$). By symmetry, the same margins apply when traders sell at the bid $1-s$. Weighting these two outcomes by the informed share $p$ among base-quote fills gives the half-spread at which the venue breaks even:

\[
s^*(\gamma)=p v=\frac{\alpha(1-\gamma)v}{1-\alpha\gamma}.
\]

This break-even half-spread is strictly decreasing and strictly concave in $\gamma$, running from the passive benchmark $s^*(0)=\alpha v$ down to $s^*(1)=0$ when all informed orders are screened out. As a result, a venue quoting a base half-spread $s$ earns an expected markout of

\[
M(\gamma,s)=s-s^*(\gamma)
\]

per unit of risky-asset volume filled at its base quote (proof and derivatives appear in Appendix~\ref{app:prop1-proof} as a straightforward extension of Glosten--Milgrom).

\end{proposition}

The economic effect of better screening looks different depending on whether we measure it (1) per completed fill or (2) per arriving order. Per fill, the break-even spread $s^*(\gamma)$ falls fastest as $\gamma$ approaches $1$ (strict concavity). Once most informed orders are already filtered out, removing one more accounts for a larger fraction of the remaining fills, cutting adverse selection per fill more sharply. Per arriving order, however, earnings behave linearly. At a fixed spread $s$, each informed order that the venue screens out avoids the exact same expected loss $v-s$. Assuming screened orders earn zero markout, the venue's expected gross markout per arrival is $(1-\alpha\gamma)M(\gamma,s)=s-\alpha v+\alpha\gamma(v-s)$, which increases linearly in $\gamma$ with constant slope $\alpha(v-s)$. Evaluating whether a faster pricing system is profitable overall would also require weighing these gains against its infrastructure and operating costs.

\begin{corollary}[Conditional undercutting of a passive venue]\label{cor:undercutting}

Proposition~\ref{prop:break-even} directly answers our first question from Section~\ref{sec:intro}: how an active venue can simultaneously beat a passive pool's prices and earn a positive markout. Suppose a passive venue faces the original trader population and quotes its break-even half-spread $s_0=\alpha v$. For any positive screening rate $\gamma>0$, the active venue's break-even spread is strictly lower ($s^*(\gamma)<s_0$), so it can quote a spread $s_q$ strictly between the two: $s^*(\gamma)<s_q<s_0$. On every fill at that base quote, the trader saves $s_0-s_q$ relative to the passive pool, while the active venue keeps an expected gross markout of $s_q-s^*(\gamma)$. Together, the trader's price improvement and the venue's positive markout split the screening surplus $s_0-s^*(\gamma)$.

\end{corollary}

Returning to our 100-arrival example ($\alpha=0.5$, $\gamma=0.5$), suppose the fundamental value moves by $v=60$ basis points (bps) in either direction (where 1 bp is 0.01\% of the initial midpoint). With half of its fills informed, the passive venue needs a $30$ bp half-spread to break even; with only one-third of its fills informed, the active venue needs just $20$ bps. At a $25$ bp half-spread, both sides split that $10$ bp advantage evenly: traders save $5$ bps and the venue earns $5$ bps per fill in expectation.

Two qualifications apply to this benchmark. First, in practice, refreshing quotes or adjusting fees may also screen out some \emph{uninformed} orders. As long as the venue screens informed orders at a higher rate than uninformed ones, the informed share among remaining fills still falls. The same cost comparison then holds provided screening preserves the expected markout within each trader type (rather than selectively dropping the most profitable uninformed trades). Second, we hold the arriving trader population fixed throughout Section~\ref{sec:pricing}. If active venues instead draw away uninformed and informed orders from passive pools at different rates, the residual flow reaching passive pools changes in toxicity; Appendix~\ref{app:residual-flow} analyzes this spillover effect on a passive venue.

\section{Split-Route Slippage Extraction}\label{sec:split-route}

Section~\ref{sec:pricing} asked which orders fill at a venue's posted price. We now turn to what happens \emph{after} a trader commits to a swap aggregator's split route. First, we derive a sharp bound on how much output a single leg can withhold while still clearing the router's checks. Second, we analyze which share of an order a venue prefers, comparing a venue that adjusts its shortfall at execution with one that fixes it in advance.

\subsection{The execution constraint}\label{sec:exec-constraint}

Suppose a trader has accepted an \emph{exact-input order} (fixing the input token amount to receive a variable amount of the output token), so both the total input and its split across venues are already set. We focus on \emph{parallel legs} that each convert their input share into the same final token, allowing the router to sum all leg outputs directly. A \emph{multi-hop path} adds one wrinkle: if a swap buys WETH first and then trades it for another token, the intermediate WETH cannot be added directly to the trader's final output.

The router quotes a total output of $Y_q=\sum_i Y_{i,q}>0$. Given a route-level slippage tolerance $\tau\in(0,1)$, it sets a \emph{terminal floor} $L=(1-\tau)Y_q$ and settles the swap only if actual total output $R$ meets or exceeds $L$. The leg under study, leg $k$, quotes $Y_{k,q}=\lambda Y_q$, representing a share $\lambda\in(0,1]$ of the route's quoted output. If leg $k$ delivers only $(1-m)Y_{k,q}$, then $m\in[0,1]$ is its proportional shortfall and $D_k=mY_{k,q}$ is the number of missing output tokens.

The router may also impose a minimum on leg $k$ itself. Let $\theta\in[0,1]$ denote the maximum fraction of its own quote that leg $k$ is allowed to miss, so it must deliver at least $(1-\theta)Y_{k,q}$. Setting $\theta=1$ imposes no per-leg floor beyond nonnegative output. To isolate how much of the route's slippage allowance a single leg can absorb, we first assume all other legs (\emph{companion legs}) fill exactly at quote. Throughout, leg and route totals treat fees and other transfers on the same basis.

\begin{proposition}[Sharp single-leg extraction bound]\label{prop:extraction-bound}

When companion legs execute at quote, any swap that settles must satisfy

\[
m\le\min\left(\frac{\tau}{\lambda},\theta\right),
\qquad
D_k\le D_{\max}=Y_q\min(\tau,\lambda\theta).
\]

\end{proposition}

In words, when the per-leg cap is looser than the route tolerance ($\theta>\tau$), shrinking a leg's share $\lambda$ scales up its permitted percentage shortfall by $1/\lambda$, up to $\theta$.

To see why the bound holds, write actual total output as $R=Y_q-D_k$. The terminal floor allows at most $\tau Y_q$ missing units across the whole route, while the leg floor allows at most $\theta Y_{k,q}=\lambda\theta Y_q$ missing units on leg $k$. Delivering $Y_{k,q}-D_{\max}$ satisfies both checks, so the bound is sharp whenever the venue can choose any output up to its quote. In practice, discrete token units and limits on executable prices can restrict what a venue attains. If the router sets $\theta\le\tau$, the per-leg floor alone ensures $m\le\tau$ regardless of the leg's share.

Figure~\ref{fig:split-route} illustrates both ways to read Proposition~\ref{prop:extraction-bound}. Under the terminal floor alone ($\theta=1$), the 200-unit leg can miss 100 units. Relative to the leg, that is an $m=100/200=50\%$ shortfall; relative to the route, it is $\lambda m=100/10{,}000=1\%$. The small share amplifies the percentage loss on the leg while leaving the 100-unit route limit unchanged. Conversely, a very small leg can run out of output before the aggregate floor binds. For instance, a leg quoting only 50 of those 10,000 units could miss its entire quote and still use only half of the 100-unit allowance.

Notice that Proposition~\ref{prop:extraction-bound} uses the leg's share of quoted \emph{output} ($\lambda=Y_{k,q}/Y_q$), rather than its share of \emph{input} ($w=Q_k/Q$). The input share tells us how the router divided the trader's funds across venues. If one venue quotes fewer output tokens per unit of input than the others, its contribution to the quoted total is smaller than its input share suggests. The two weights coincide for leg $k$ only when its quoted output per unit of input matches the route average.

Deviations on companion legs change how much room the terminal floor leaves. In Figure~\ref{fig:split-route}, if the companion quoting 9,800 delivers only 9,780, the smaller leg must deliver at least 120 to reach 9,900, cutting its maximum shortfall to 80 units. If the companion delivers 20 extra units instead, the terminal floor leaves room for a 120-unit shortfall (still subject to the smaller leg's own floor).

More generally, let $C=\sum_{j\ne k}(Y_j^{\mathrm{actual}}-Y_{j,q})$ denote the companion legs' combined deviation from quote in final-token units (positive when companions outperform). Including the focal leg gives total output $R=Y_q+C-D_k$. Provided every companion clears its own floor, a focal leg delivering at or below quote satisfies

\[
0\le D_k\le\min(\theta Y_{k,q},\tau Y_q+C).
\]

If companion shortfalls exceed the whole route allowance ($\tau Y_q+C<0$), no nonnegative shortfall is feasible: to settle the trade, the focal leg must actually deliver at least $-(\tau Y_q+C)$ units \emph{above} its quote. Similarly, if multiple legs underdeliver while the rest fill at quote, their combined shortfalls must fit inside the single route allowance $\tau Y_q$.

Once a trader commits to a split route, a venue may therefore be able to withhold part of its quoted output while passing every router check. We refer to the deliberate use of this pricing discretion after routing as \emph{post-routing hold-up}, adapting the classic hold-up problem in contract theory~\cite{klein1978vertical}. In Klein, Crawford, and Alchian~\cite{klein1978vertical}, once one party makes a specialized commitment under an incomplete contract, the counterparty can exploit that lock-in ex post to appropriate the committed surplus. Here, the signed swap transaction commits the trader to the routed venues, while an aggregate-only slippage check acts as an incomplete contract that fails to bind each leg individually.

\emph{Split-route slippage extraction} is the specific onchain attack mechanism that leverages this post-routing hold-up in our setting. Traditional financial markets generally lack publicly viewable, atomic split routes that bundle multiple competing venues under a single shared slippage floor. This attack becomes relevant in onchain markets, when the above mechanism enables the venue on a small leg to exploit post-routing hold-up to extract the entire order's slippage tolerance due to a shared route check.

\subsection{Why a loss leader may prefer a small share}\label{sec:loss-leader}

Proposition~\ref{prop:extraction-bound} describes what the router allows, but which share of an order would a venue actually want? A larger allocation increases the volume a venue serves, so its preference depends on what it earns simply by honoring its quote. Let $b$ denote that \emph{base gross margin} per unit of quoted output. Two cases follow naturally. (1) A \emph{loss-leading} venue ($b<0$) quotes below cost to attract flow, such as quoting $s_q<s^*(\gamma)$ on the buy-side cohort in Section~\ref{sec:pricing}. (2) A legitimate market maker ($b>0$) earns a positive margin even when honoring its quote. Appendix~\ref{app:boundary-cases} converts Section~\ref{sec:pricing}'s spread difference into output-token units and explains why cohort composition matters.

To compare allocations cleanly, we hold total quoted output $Y_q$, the order-flow mix, and the base margin $b$ fixed as the venue's output share $\lambda$ varies. Suppose companion legs fill at quote, the venue attains the bound in Proposition~\ref{prop:extraction-bound} at every share, and it keeps every unit it withholds at a fixed output-token value. Its gross payoff in output-token units is then

\[
\Pi(\lambda) = Y_q\left[b\lambda + \min(\tau,\lambda\theta)\right].
\]

One implication stands out before we even optimize over $\lambda$: withholding output increases the payoff term $\min(\tau,\lambda\theta)$ regardless of the sign of $b$. Split-route extraction can therefore enter the optimal response of both a pure spoofing venue ($b<0$) and a legitimate market maker with a genuine screening edge ($b>0$). Where the two diverge is in the share of the order they prefer.

\begin{corollary}[The loss-leader kink]\label{cor:loss-leader-kink}

Suppose the per-leg cap is looser than the route tolerance ($0<\tau<\theta$) and compare all shares $\lambda\in[0,1]$, including zero allocation. Below the threshold $\lambda=\tau/\theta$, the per-leg cap binds and each additional unit of quoted output contributes $b+\theta$ to payoff. Above $\lambda=\tau/\theta$, the route's aggregate floor already caps retention at $\tau Y_q$, so each additional unit contributes only the base margin $b$. Hence the interior kink $\lambda^*=\tau/\theta$ (the smallest share that captures the full route allowance) is the unique maximizing share precisely when $-\theta<b<0$. At $b=0$, every share at or above $\tau/\theta$ ties. For a venue with a positive base margin ($b>0$), extra volume remains profitable beyond the kink, so it prefers the entire order ($\lambda=1$). When a binding per-leg floor holds ($\theta\le\tau$), the leg floor limits retention across all shares and this interior kink disappears. Appendix~\ref{app:boundary-cases} details the remaining boundary cases and links $b$ to Section~\ref{sec:pricing}'s pricing benchmark.

\end{corollary}

\begin{figure}[tbp]
\caption{Break-even half-spread per unit of $v$ for $\alpha=0.5$ (left) and gross payoff as quoted output share varies (right). The right panel uses $Y_q=10{,}000$, $\tau=1\%$, $\theta=1$, and $b\in\{-1.5\%,0,+1.5\%\}$.}
\label{fig:screening-profit}
\centering\vspace{4pt}
\includegraphics[width=0.96\textwidth]{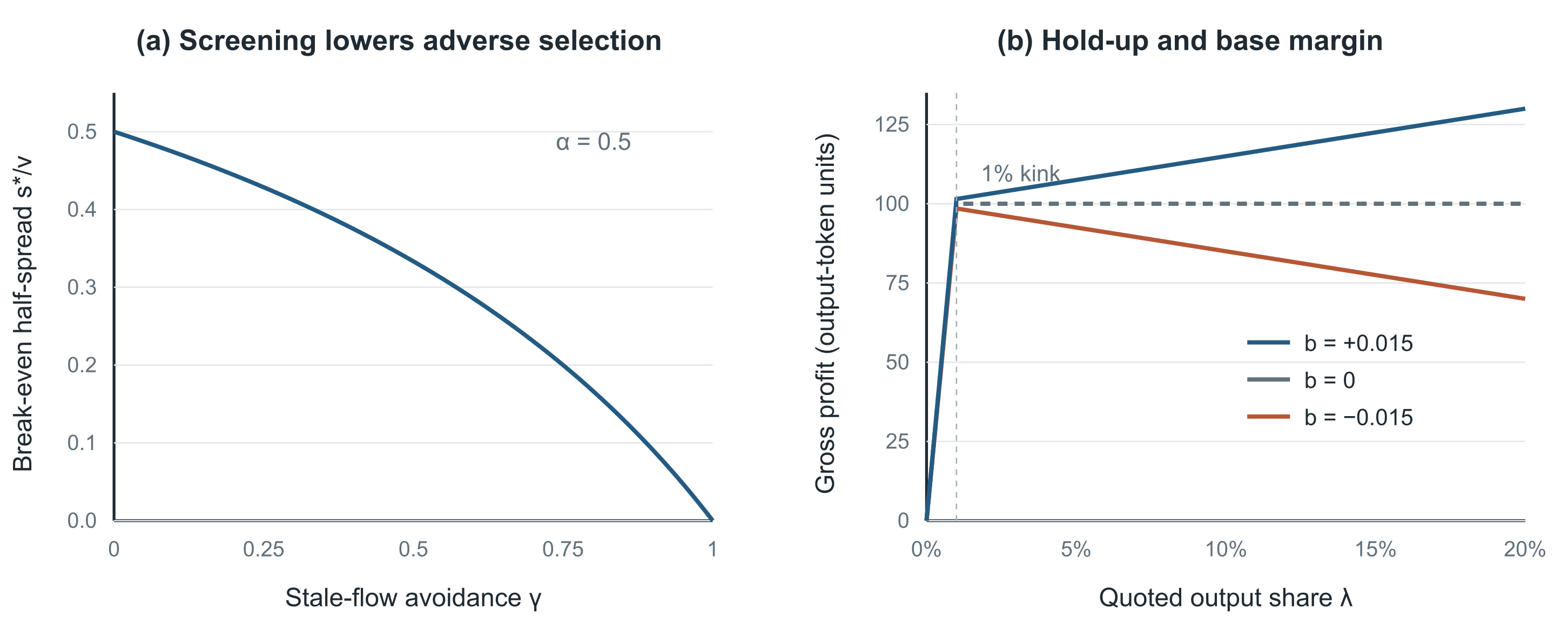}
\vspace{2pt}
\end{figure}

Figure~\ref{fig:screening-profit} places the pricing and execution models side by side. In the left panel, screening half of the informed orders lowers the break-even spread to $s^*/v=1/3$ in our Section~\ref{sec:pricing} example. In the right panel, a route quotes 10,000 units with a 100-unit aggregate allowance ($\tau=1\%$) and no per-leg floor ($\theta=1$). Moving from a 1\% share to a 5\% share increases the venue's quoted volume from 100 to 500 units, while the most it can withhold stays capped at 100 units. On the loss-leading curve ($b=-1.5\%$), those 400 extra quoted units cost 6 units of base margin, pulling payoff down. On the profitable curve ($b=+1.5\%$), they earn 6 extra units, while at $b=0$ the two shares tie.

In essence, if a pure spoofer (loss leader) is awarded higher volume in a routing than fulfills the kink, the spoofer is forced to fill the remainder at their spoofed price while only extracting the same amount allowed by the kink. The result is they naturally would prefer to size their spoofed bids for small shares of the total routing that target the size of the kink. This contrasts with the legitimate market maker who can still profitably serve more volume yet can still opportunistically extract from the kink size.

Note that these payoff curves compare hypothetical allocations rather than equilibrium router splits. Predicting which share an optimizing router~\cite{angeris2022optimal} actually assigns would also require the competing venues' depth schedules and the router's allocation rule.

\subsection{Pricing before the venue observes the tolerance}\label{sec:fixed-shortfall}

Corollary~\ref{cor:loss-leader-kink} assumes the venue can tailor its shortfall to the trader's slippage tolerance $\tau$. In practice, a venue called inside a split route often cannot observe $\tau$ and instead sets its quote degradation ahead of time (for instance, through a fixed rate offset or dynamic fee rule). To isolate this timing difference, suppose the venue always delivers a fixed fraction $1-d$ of its quote, where $0<d\le 1$, keeping the same assumptions on companion fills, retention, valuation, and base margin $b$. A reverted trade yields zero. We first compare allocations at a fixed $\tau$.

\begin{corollary}[A fixed proportional shortfall]\label{cor:fixed-shortfall}

Under a fixed shortfall $d$, a positive allocation clears both output checks precisely when $d\le\theta$ (passing the leg check) and $\lambda d\le\tau$ (passing the route check). The venue's gross payoff is therefore

\[
\Pi_d(\lambda)=Y_q\lambda(b+d)\,\mathbf{1}\{d\le\theta,\ \lambda d\le\tau\}.
\]

Suppose $d\le\theta$ and $b+d>0$ (so each filled unit is profitable after the shortfall). Payoff increases strictly across all shares that clear, so the unique maximizing share is $\lambda^*=\min(1,\tau/d)$. Whenever the venue's fixed shortfall exceeds the route tolerance ($d>\tau$), the trade settles at $\lambda=\tau/d$ and reverts at every larger share. This highlights a sharp contrast with Corollary~\ref{cor:loss-leader-kink}. An adjustable venue can still fill larger shares by trimming the percentage it withholds, whereas a fixed-shortfall venue breaks the transaction. As a result, even a venue with a positive base margin ($b>0$) prefers the interior share $\tau/d<1$ when $d>\tau$. The two interior cutoffs coincide when $d=\theta>\tau$.

\end{corollary}

Returning to the 10,000-unit order in Figure~\ref{fig:split-route}, suppose a venue always misses half of its quote ($d=50\%$). Under the terminal check alone, it can settle a 200-unit leg (delivering 100 units and meeting the 9,900-unit floor). If it instead quotes 300 units of that same order and delivers 150, the route falls 50 units short of the minimum and reverts. In contrast, a venue able to adjust its fill can deliver 200 units on that 300-unit leg and still retain 100.

The remaining parameter cases are straightforward. If $d>\theta$, every positive allocation fails the leg check. If $d\le\theta$ and $b+d=0$, all allocations tie at zero; if $b+d<0$, the venue prefers zero allocation over filling at a net loss (and a costless revert also yields zero). Table~\ref{tab:allocation-prefs} summarizes the allocation comparisons across Corollaries~\ref{cor:loss-leader-kink} and~\ref{cor:fixed-shortfall}.

\begin{table}[tbp]
\caption{Allocation preferences at a given tolerance when companions fill at quote. A venue that adjusts delivery attains the largest feasible shortfall. Appendix~\ref{app:boundary-cases} gives the remaining boundary cases for that venue.}
\label{tab:allocation-prefs}
\centering\small\renewcommand{\arraystretch}{1.15}\vspace{3pt}
\begin{tabularx}{\textwidth}{>{\raggedright\arraybackslash}p{0.25\textwidth} >{\raggedright\arraybackslash}p{0.21\textwidth} >{\raggedright\arraybackslash}p{0.19\textwidth} >{\raggedright\arraybackslash}X}
\textbf{Venue's choice} & \textbf{Shares that clear the output checks} & \textbf{Retained output on a fill} & \textbf{Preferred share under the stated margin condition} \\
\midrule
Adjusts delivery, $\theta>\tau$ & All positive shares & $Y_q\min(\tau,\lambda\theta)$ & $\tau/\theta$ if $-\theta<b<0$ \\
Adjusts delivery, $\theta\le\tau$ & All positive shares & $\lambda\theta Y_q$ & $1$ if $b+\theta>0$, $0$ if $b+\theta<0$ \\
Fixes $d\le\theta$ in advance & $0<\lambda\le\min(1,\tau/d)$ & $\lambda dY_q$ & $\min(1,\tau/d)$ if $b+d>0$ \\
\end{tabularx}
\vspace{2pt}
\end{table}

When the venue knows only the distribution of user tolerances rather than a single $\tau$, its expected gross payoff for $d\le\theta$ becomes

\[
Y_q\lambda(b+d)\Pr(\tau\ge\lambda d\mid\lambda,d),
\]

assuming the margin on successful fills stays fixed. Here a larger allocation introduces a basic trade-off: it raises earnings \emph{conditional} on settlement, while lowering the \emph{probability} that the trade clears. Whether an interior share maximizes this product depends on the tolerance distribution. Equality ($\tau=\lambda d$) counts as settlement, which can create jumps in expected payoff if many users pick the same default tolerance (Appendix~\ref{app:uncertain-tolerances}).

\subsection{What limits attainable extraction}\label{sec:limits}

Proposition~\ref{prop:extraction-bound} bounds the largest shortfall compatible with given companion outputs, but several frictions limit what a venue can attain in practice. First, a venue called inside a swap may know neither the router's terminal minimum nor what subsequent legs will return. Second, companion legs can themselves underdeliver: under a fixed shortfall $d$, a companion deviation $C$ shifts the route condition to $\lambda d\le\tau+C/Y_q$, so a shortfall on another leg can cause an otherwise feasible trade to revert. Third, our static payoffs omit both the gas or opportunity cost of failed attempts and the repeated-game cost of an aggregator diverting future order flow after observing poor fills.

Measuring economic harm and profit also requires looking beyond the quote shortfall alone. The quote sets a natural benchmark for execution quality, not a complete measure of trader welfare. If a venue quoted 200 units and delivered 100, the quote-relative shortfall is 100 units. However, if the next-best route feasible at the order's size would have delivered 150, the trader's economic loss relative to that alternative is 50 units. On the venue side, measuring net operator profit similarly requires accounting for protocol fees, outside LP shares, gas, and hedging costs.

\subsection{Comparison with sandwich attacks}\label{sec:sandwich}

Both a classical sandwich attack~\cite{daian2020flash,heimbach2022sandwich,zhou2021high} and split-route slippage extraction draw from the same pool of value: the trader's slippage allowance under the router's terminal output check. The key difference lies in who extracts it and at what cost. In a classical sandwich, an external searcher trades before and after the victim, bearing the costs of moving the pool's price, securing transaction ordering, and paying trading fees. In split-route slippage extraction, the venue is already the counterparty inside the routed swap and uses post-routing hold-up to worsen the fill directly without competing for external transaction ordering.

Finally, note that a leg's output shortfall and its execution price change use different denominators. Holding input fixed, delivering a fraction $1-m$ of quoted output (for $m<1$) divides the trader's output per unit of input by $1-m$, raising the average price paid per unit of output by $m/(1-m)$ relative to the quote. Thus the 50\% output shortfall in Figure~\ref{fig:split-route} \emph{doubles} the effective price paid on that leg ($0.5/0.5=100\%$). Computing how much a passive pool's marginal price would have to move (or how much capital an external searcher would need to produce the same effect) would additionally require the pool's trading curve and initial state.

\section{Execution Information and Router Design}\label{sec:router-design}

Section~\ref{sec:split-route} showed how aggregate-only router checks enable split-route slippage extraction and how venue incentives depend on whether a venue observes the trader's slippage tolerance. We now turn to three practical questions: what venues can actually observe at settlement, how swap routers can close this loophole, and how aggregators can monitor venues.

\subsection{Information available at settlement}\label{sec:info-settlement}

Corollaries~\ref{cor:loss-leader-kink} and~\ref{cor:fixed-shortfall} draw a sharp distinction between a venue that observes the route's slippage tolerance and one that does not. In practice, the router sees the entire swap, whereas a venue called for a single leg often sees much less. On the EVM, a pool can read its own call parameters and accessible onchain state~\cite{solidity2026units}, while the router's terminal minimum typically appears only in the outer calldata sent to the router. On Solana, a program with access to the \emph{instructions sysvar} (a system record of all instructions in the transaction) can inspect the other planned calls in the same transaction~\cite{solana2026sysvar}. Even then, reading a planned call does not reveal its eventual output until that leg executes.

Timing also separates what the aggregator sees when it requests a quote from the chain state the router encounters at settlement, as documented for Base Flashblocks~\cite{0x2026a,basedocs2026flashblocks}. That interval gives a venue with pricing discretion a window to update its terms after the trader commits to a route.

\subsection{Binding per-leg floors}\label{sec:per-leg-floors}

Proposition~\ref{prop:extraction-bound} points directly to the simplest defense: a router can enforce an output floor on each leg tied to the quote the trader accepted~\cite{candor2025}. Setting $\theta=\tau$ gives every leg the same percentage slippage tolerance as the full route, eliminating small-leg amplification even when companion legs outperform. In Figure~\ref{fig:split-route}, the leg quoting 200 units would have to deliver at least 198, so its 100-unit fill would fail even though the companion delivered at quote. For parallel legs delivering the final token, enforcing this floor on every leg automatically guarantees at least $(1-\tau)\sum_i Y_{i,q}=L$ in total.

This protection comes with a concrete trade-off: the router gives up cross-leg flexibility. Suppose the 200-unit leg delivers 197 units while its companion delivers 9,803 (3 units better than quote). The trader would receive all 10,000 quoted units in total, yet the smaller leg misses its own 198-unit minimum by one unit. An aggregate-only check accepts that offset, whereas a per-leg check forces the router either to find a replacement venue or to revert the swap. Setting tighter per-leg caps ($\theta<\tau$) makes this trade-off more pronounced.

Enforcing this guarantee reliably requires (1) a committed leg quote tied to the intended input allocation and (2) a measurement of what the leg actually delivered, net of applicable fees. Measuring balance changes around the leg call ensures that tokens already sitting in the router cannot mask a shortfall. On a multi-hop path, a floor in an intermediate token protects that local exchange at its specified input, while the trader still needs a terminal floor in the final token.

\subsection{Atomic comparison and fallback routing}\label{sec:atomic-fallback}

When a single leg misses its floor, reverting the entire swap can be costly if another venue can still fill that portion acceptably. To soften this trade-off, a router can compare candidate venues again at settlement and switch to an alternative if the primary leg falls short. KyberSwap's Smart Settlement~\cite{kyber2026smart} illustrates this approach in practice.

How much protection a fallback actually provides depends on what the router treats as a failed leg. A pool call can complete without reverting onchain and still return too little output; if the router treats that call as final, the input is already spent. An \emph{atomic fallback} instead wraps the candidate fill and its leg-floor check inside a single reversible attempt within the transaction. Any fill below the committed floor rolls back that sub-call, restoring the input tokens for a backup venue. The backup leg must clear the same leg floor, and the completed route must still clear its terminal minimum, giving the trader an acceptable fill whenever alternative liquidity is deep enough.

Comparing quotes inside the transaction also narrows the timing gap between quoting and settlement. Even so, enforcing an output check after the swap remains essential whenever a venue can respond differently to a quote query and to an actual token transfer.

\subsection{What markouts and execution gaps can tell us}\label{sec:markouts-gaps}

While per-leg floors protect individual trades, aggregators and researchers also need ways to tell legitimate active pricing apart from post-routing hold-up in historical data. Stale-flow screening (Section~\ref{sec:pricing}) changes which orders fill at the posted price, whereas post-routing hold-up (Section~\ref{sec:split-route}) changes how much output a trader receives. Because both raise a venue's measured margin, observed markouts alone mix the two effects. For the fixed buy-side cohort in Appendix~\ref{app:boundary-cases}, where one unit of the risky asset has expected value $\overline V=1+s^*(\gamma)$, withholding a fraction $m$ of quoted output gives expected num\'eraire profit per quoted unit of

\[
s_q-s^*(\gamma)+\overline V m.
\]

The first term is the base-quote markout from Section~\ref{sec:pricing}'s screening edge, while the second term values the output withheld after routing. For a common $m<1$, dividing by $1-m$ gives profit per unit delivered. Comparing that figure with empirical markouts also requires matching the reference price, horizon, and trade cohort.

Three diagnostic checks can help an aggregator separate legitimate repricing from hold-up. First, consider a trader buying WETH: if the reference price of WETH rises between quote and settlement, the same input naturally buys less WETH without any hold-up. An aggregator can therefore compare quote-to-fill gaps across orders of similar size and direction, conditioning on reference-price moves, inventory, and the time elapsed since the quote. This reverses the approach of Yang, Klages-Mundt, and Gudgeon~\cite{yang2023oracle}, who use onchain swap prices to audit external price feeds. Persistent shortfalls when the reference price barely moved merit scrutiny, although lagging reference feeds and inventory changes can still confound the comparison.

Second, the relationship between a leg's shortfall and its allocated share $\lambda$ distinguishes the two extraction regimes in Section~\ref{sec:split-route}. Holding tolerance fixed and companions at quote, a venue hitting Proposition~\ref{prop:extraction-bound}'s bound delivers a declining shortfall $m=\tau/\lambda$ across shares whenever the aggregate floor binds. In contrast, a venue fixing its shortfall $d$ in advance delivers the same proportional shortfall on every trade that settles, while no share above $\tau/d$ clears when $\tau<d\le\theta$. Proposition~\ref{prop:extraction-bound}'s upper bound alone predicts neither pattern, and testing for a revert cutoff requires observing committed quotes, minimums, and attempted allocations, including trades that failed to clear.

Third, where contract interfaces permit, an aggregator can compare simulated quotes across different call contexts (such as varying the transaction origin). Some query paths, including the Balancer v3 Vault path examined in Section~\ref{sec:origin-gated}, restrict that choice. Even a representative simulation still leaves time for the pool state to change before settlement. Ultimately, monitoring informs future routing decisions, whereas committed per-leg output floors protect the trader on the current order.

\section{Empirical Context and Simulation-Dependent Pricing}\label{sec:empirical-context}

We now move from theory to onchain data. This section covers three steps: (1) placing our model in the context of recent empirical studies and practitioner audits (Section~\ref{sec:active-audits}), (2) showing how programmable pools generate different prices during simulation versus execution via origin-gated rate providers (Section~\ref{sec:origin-gated}), and (3) explaining why onchain records must separate posted fees from post-routing shortfalls (Section~\ref{sec:posted-fees}). Section~\ref{sec:experiments} then tests deployed routers directly and inspects split-route execution in live transactions.

Across Sections~\ref{sec:empirical-context} and~\ref{sec:experiments}, each data source answers a different part of the puzzle. Public transaction records show realized token transfers and (where decodable) the trader's minimum output. Controlled fork tests show directly which shortfalls deployed router paths accept or revert. Replaying a pool's quote against the exact same historical block state lets us measure how call context changes quoted prices without confounding price moves between blocks. Reconstructing a trader's original slippage tolerance from historical swaps, however, still requires assumptions about both the aggregator's private quote and how the companion legs filled.

\subsection{Active liquidity, hook audits, and quote degradation}\label{sec:active-audits}

Existing empirical work documents both sides of active pricing. Solmaz, Heimbach, and Milionis~\cite{solmaz2026active} compare canonical single-maker propAMMs with passive AMMs on Solana, Base, and Monad. Using trades arriving when the reference price is quiet as a proxy for retail flow, they find tighter average half-spreads for propAMMs on all three chains: 0.26 versus 2.59 basis points (bps) on Solana, 1.26 versus 1.38 bps on Base, and 1.62 versus 8.60 bps on Monad.

Valuing fills against the reference price two seconds later, the same study reports positive markouts for propAMMs (+0.37 bps on Solana and +1.19 bps on Base) alongside negative markouts for passive pools ($-0.22$ bps and $-0.62$ bps)~\cite{solmaz2026active}. Notice why these published averages cannot simply be plugged into Section~\ref{sec:pricing}'s benchmark to estimate screening accuracy $\gamma$. In Section~\ref{sec:pricing}, because $s^*(\gamma)\ge 0$, expected markout satisfies $M(\gamma,s)=s-s^*(\gamma)\le s$ for a common trade cohort at a single base spread. On Solana, the +0.37 bp markout (measured across all fills) exceeds the 0.26 bp half-spread (measured on the quiet-market subsample), so the two figures cover different cohorts and cannot jointly calibrate that benchmark. Estimating $\gamma$ directly would also require observing orders that never filled at the base quote and separating any withheld output from the base margin.

The same study also highlights that quote-to-fill gaps are common in practice. For Tessera WETH/USDC on Base, 39\% of swaps achieve the execution implied by the previous block's state, while average execution is 1.08 bps worse (0.56 bps worse weighted by volume)~\cite{solmaz2026active}. Its residual routing category (covering split orders, longer routes, and unresolved companion legs) accounts for 52.6\% of propAMM notional volume on Base and 28.1\% on Solana. Comparing fills to previous-block state can mix legitimate repricing, inventory shifts, intervening swaps, and post-routing degradation.

Practitioner audits supply more direct evidence of simulation-dependent pricing in the wild. On Base, 0x~\cite{0x2026a} estimates a typical impact of 5--10 bps from adverse quote degradation and reports fills up to 40 bps worse than its reference pool. In a separate audit of 84,163 Uniswap v4 hooks across six chains, 0x~\cite{0x2026b} classifies 54.2\% as malicious; one Base hook alone collected roughly \$143,037 in fees across 3,946 charged fills. Enso~\cite{enso2026a,enso2026b} likewise documents simulation-dependent execution terms on Polygon and Ethereum (in Section~\ref{sec:reconstructions}, we use archived same-state queries on an Ethereum Curve pool to separate call-context price differences cleanly from changes between blocks).

Together, these studies and audits document quote-to-fill degradation and simulation-dependent pricing, yet they do not examine how split routing amplifies shortfalls on small legs, enabling the proportionally much larger single-leg attacks in split-route slippage extraction.

\subsection{Origin-gated rate providers}\label{sec:origin-gated}

How does a pool contract return an attractive price during routing simulation and a worse price at settlement? One concrete mechanism uses an \emph{origin-gated rate provider}. A rate provider is an auxiliary contract that supplies an exchange rate to a pool's swap calculation. When an aggregator simulates a swap offchain, the transaction \emph{origin} (the external account initiating the transaction) can default to the zero address, whereas every mined swap has a nonzero origin. If the rate provider returns a different value for a zero origin than for a nonzero origin, the exact same input amount and pool balances yield two different outputs. Replaying both call contexts against a fixed historical block state lets us isolate that pricing gap cleanly, even on transactions that settle without error.

Our case studies (archived in~\cite{archive2026}) examine cloned Balancer v2 Gyroscope E-CLP pools and a Balancer v3 stable pool on Arbitrum, where operators can steer pricing through rate providers even though outside LPs supply the pool's liquidity. To check how widespread this pattern is, we scan the deploying addresses across Ethereum, Arbitrum, Polygon, and Avalanche and identify 158 contracts exposing a \texttt{setRateOffset} function. At the archive snapshot, 87 returned two usable rates while 71 lacked a usable comparison. Of those 87 pairs, 44 differed by more than 1 bp in absolute value, and the zero-origin rate was higher in 33 of those 44.

On Arbitrum, rate provider \texttt{0x49fd\ldots 8358} illustrates how large and actively managed these offsets can be. It computes a base rate from a three-second Uniswap v3 time-weighted average price (TWAP) and adds an owner-set offset whenever the transaction origin is the zero address. At block 450,700,000, it returned 1.020204 for a zero origin versus 1.000200 for a nonzero origin, a gap of roughly 200 bps relative to the latter. In the archived Balancer v3 Vault queries, zero-origin calls returned quotes while nonzero-origin calls reverted, so we can compare the underlying rates directly even though only one call context returned a Vault output quote.

Onchain parameter logs confirm active operator control over this offset. Between 2 and 9 April 2026, the owner submitted 15 offset updates, including flipping the offset from $-2\%$ to $+2\%$ over 37 blocks. The pool recorded no swaps while the offset stood at $+25\%$ or $+15\%$. These logs establish that the operator varied the pricing parameter over time, while leaving the aggregator's original private quote unobserved.

On Base, the seven original WETH/USDC pools in our split-route sample allow us to compare full output quotes directly across both call contexts. Across 68 paired queries evaluated at the preceding block's state in April 2026, zero-origin queries returned 70.9--77.5 bps more output than nonzero-origin queries. Measured relative to the nonzero-origin quote, those output gaps tracked the directional rate offsets to within 0.53 bps, while the pool fee remained 0.44\% under both contexts. In a separate, later factory sample (\texttt{0x16ca\ldots 6976}), 19 of 37 pools exhibited rate gaps of 24--26 bps at the archive snapshot~\cite{archive2026}.

To connect these measured rate gaps back to Corollary~\ref{cor:fixed-shortfall}, recall that the fixed shortfall $d$ is expressed as a fraction of \emph{quoted output} (rather than realized output). A rate offset can affect output differently across trade directions, sizes, and pool states. Even in the clean case where the zero-origin quote is exactly $1+\delta$ times the nonzero-origin quote and the latter matches the fill, the corresponding shortfall is $d=\delta/(1+\delta)$. For instance, a 200 bp quote uplift translates to a 196.08 bp shortfall. Under a hypothetical 55 bp route tolerance with companion legs filling at quote, Corollary~\ref{cor:fixed-shortfall}'s clearing condition ($\lambda d\le\tau$) would then cap the venue's feasible output share at $\lambda\le 28.05\%$. Applying this calculation to an observed swap still requires that trade's own quote and minimum, a distinction we illustrate with a large Base allocation in Section~\ref{sec:reconstructions}.

\subsection{Posted fees and remaining slippage room}\label{sec:posted-fees}

Interpreting live swap records requires one more distinction: a trade can look expensive against a reference price without any post-routing hold-up. If a pool charges a high \emph{posted fee} that the aggregator already included in its quote, the swap delivers exactly what was quoted even though execution sits well below the reference price. We therefore separate (1) markup against a reference price from (2) shortfall against the trader's committed quote.

Because onchain records reveal the trader's final receipt $R$ and minimum $L$, but not the aggregator's private quote $Y_q$ or original tolerance $\tau$, we can directly measure only \emph{remaining slack}: $\sigma=(R-L)/R$, the fraction of the receipt the trader could still have lost before hitting the minimum. In Figure~\ref{fig:split-route}, remaining slack is zero even though the trader set a 1\% slippage tolerance. Substituting $L=(1-\tau)Y_q$ relates the unobserved quote shortfall to $\tau$ and $\sigma$:

\[
1-\frac{R}{Y_q}=\frac{\tau-\sigma}{1-\sigma}.
\]

This identity shows why remaining slack alone cannot identify a shortfall without knowing $\tau$. If a swap finishes with 55 bps of remaining slack, an original tolerance of 55 bps implies execution right at quote (meaning any markup against a reference price was already priced into the quote). On the exact same trade, an original tolerance of 100 bps would instead imply a 45.25 bp shortfall below quote.

The Arbitrum data in our archive~\cite{archive2026} illustrates why this distinction matters. Across 443 Arbitrum swaps through the OpenOcean wrapper with measurable slack, median remaining slack was 54.96 bps while median markup against the rate provider's previous-block TWAP was 41.52 bps. Of these swaps, 206 (46.5\%) clustered tightly at 54--56 bps of remaining slack. If those traders had chosen a 55 bp tolerance, that clustering would point to fills closely tracking the quote (a posted fee rather than post-routing hold-up), though we do not observe the traders' chosen tolerance.

The archive also examines a filtered subset of 220 wrapper swaps (with 45--65 bps of slack, positive markup, and pool output at least 99\% of the user's receipt), where median slack and markup were 54.99 and 48.98 bps. In 111 of those 220 cases, the ratio of pool output to user receipt exceeds one, so that ratio cannot be used as a proxy for the pool's share of order input. For comparison, the 29 Arbitrum 0x swaps with measurable slack had a median slack of 300.03 bps and a median markup of 6.70 bps.

A separate replay of Arbitrum transaction \texttt{0x0e70\ldots b429} (outside the 443 wrapper observations with measurable slack) reveals a 0.588\% dynamic fee on that swap~\cite{archive2026}. Again, determining whether the aggregator already incorporated that fee into its quote requires direct evidence about the quote.

Finally, the later Base factory sample uses a different denominator. Across 43 OKX swaps, the archive compares the decoded minimum $L$ and actual pool output $A$ against reference output $Y_{\mathrm{ref}}$ valued at the previous block's price. The median of $1-L/Y_{\mathrm{ref}}$ is 46.34 bps, median markup $1-A/Y_{\mathrm{ref}}$ is 8.72 bps, and computing $1-L/A$ trade by trade gives a median of 36.09 bps. This last quantity equals remaining slack only when the user's net receipt equals pool output, and none of these medians identifies the tolerance chosen on swaps through the original seven Base pools.

\section{Router Experiments and Production Transactions}\label{sec:experiments}

In this section, we test whether deployed swap routers allow split-route slippage extraction in practice and examine how amplified shortfalls appear in live onchain transactions. We first run controlled fork tests across six major aggregator families on Ethereum and Solana alongside an audit of live Ethereum split routes (Section~\ref{sec:controlled-tests}). We then inspect live swaps through two complementary lenses: historical quote replays that reconstruct small-leg amplification (Section~\ref{sec:reconstructions}) and same-transaction price comparisons that require no quoting assumptions (Section~\ref{sec:composite-disparities}), closing with the evidentiary boundaries of each method (Section~\ref{sec:evidentiary-limits}).

\subsection{Controlled settlement decisions and user receipts}\label{sec:controlled-tests}

We first test directly whether deployed routers accept a split swap when one leg delivers far less than quoted. Because our controlled setup fixes both the quotes and the minimum output, there is no ambiguity about $\tau$ or companion execution. In every trial, we record two outcomes separately: (1) whether the transaction settles or reverts, and (2) how many output tokens actually reach the user. Tracking both matters whenever a router checks an intermediate return value or contract balance before making the final transfer.

On Ethereum mainnet forks at blocks 26,200,630 and 26,200,831, we split a 20 WETH-to-USDC swap between a live Uniswap v2 leg and a funded mock leg, resetting each run to the exact same block snapshot. A parallel Solana test runs the mainnet Jupiter v6 binary inside LiteSVM against two fixed-rate mock legs.

Each router configuration tests a grid of two slippage tolerances ($0.5\%, 1\%$), four input shares ($1\%, 5\%, 10\%, 50\%$), and four target shortfalls: zero, the full aggregate allowance, that allowance plus 5 bps of total quoted output, and the entire focal leg quote. We cap each target at the focal quote, giving $2\times 4\times 4=32$ trials per configuration (with some targets coinciding once capped). Across eight deployed-router configurations spanning six aggregator families (256 trials) plus two Ethereum controls run at both blocks (an aggregate-only control and a control adding a 0.30\% per-leg cap), we obtain 384 trials in total (Table~\ref{tab:controlled-tests}).

\begin{table}[tbp]
\caption{Settlement decisions in the controlled tests~\cite{archive2026}. The check column describes the tested path. Appendix~\ref{app:experimental-scope} compares the user's receipt with the integer minimum.}
\label{tab:controlled-tests}
\centering\small\renewcommand{\arraystretch}{1.15}\vspace{3pt}
\begin{tabularx}{\textwidth}{>{\raggedright\arraybackslash}p{0.36\textwidth} r r r >{\raggedright\arraybackslash}X}
\textbf{Tested path} & \textbf{Trials} & \textbf{Settled} & \textbf{Reverted} & \textbf{Check in this setup} \\
\midrule
1inch V6, custom test executor & 32 & 18 & 14 & Aggregate return \\
0x Settler, \texttt{BASIC} mock leg & 32 & 18 & 14 & Aggregate output \\
Kyber MetaAggregationRouterV2, test executor & 32 & 18 & 14 & Aggregate return \\
OpenOcean ExchangeV2, test caller & 32 & 18 & 14 & Aggregate return \\
Augustus v6.2, test executor & 32 & 18 & 14 & Aggregate balance \\
Augustus v5, two entry points & 64 & 36 & 28 & Aggregate sell-side check \\
Jupiter v6, two mock legs in LiteSVM & 32 & 18 & 14 & Terminal check with zero leg minimums \\
Aggregate-only control, two blocks & 64 & 36 & 28 & Aggregate output \\
Per-leg control, two blocks & 64 & 16 & 48 & Additional 0.30\% leg cap \\
\midrule
\textbf{Total} & \textbf{384} & \textbf{196} & \textbf{188} &  \\
\end{tabularx}
\vspace{2pt}
\end{table}

The results match Proposition~\ref{prop:extraction-bound} across all 384 trials (Appendix~\ref{app:experimental-scope} compares raw integer user receipts against the specified minimum, including a one-unit dust retention quirk on Augustus v6.2). In every aggregate-only configuration, all eight trials targeting the full route allowance settled. Seven of the eight trials targeting 5 bps above the allowance reverted. The lone exception occurred at $w=1\%$ and $\tau=1\%$: because that leg was at most 1\% of quoted output (about 0.995\% on Ethereum and 1\% on Solana), even delivering zero stayed within the route allowance. In contrast, the per-leg control rejected every positive shortfall, settling only the 16 zero-shortfall trials across the two blocks. Because the smallest positive shortfall in our grid was 1.0024\% of the leg, those outcomes confirm rejection above 1\% without pinning down the exact 0.30\% cutoff.

Because our custom test callers and executors isolate logic at the router layer, proprietary production executors could still add extra checks. To see what routers configure on live mainnet traffic, we also audit a separate archive of 36 live Ethereum 0x Settler transactions containing 184 actions~\cite{archive2026}. Out of 46 actions labeled as split legs with a minimum-output field, 45 set that field to zero. The sole exception (\texttt{DODOV2}) carried a positive minimum inside a transaction that also set a positive global minimum. Three further actions carried separate terminal labels, while the generic \texttt{BASIC} interface has no explicit output-floor field at all (though a called venue or adapter can still enforce its own check).

\subsection{Reconstructing production quotes and measuring amplification}\label{sec:reconstructions}

Turning to live swaps with simulation-dependent pools, a mined transaction records what the trader received ($R$) and often specifies a terminal minimum ($L$), yet leaves no onchain record of the aggregator's private quote. For each focal leg in our archive~\cite{archive2026}, we therefore replay the exact swap input against the pool's state at the end of the preceding block under two call contexts. On Ethereum, the archive varies both transaction origin and gas price (comparing a zero-origin, zero-gas-price query with a nonzero-origin, 1 gwei query), measuring the combined call-context gap without attributing it to either variable alone. On Base, the archive compares zero-origin and nonzero-origin queries directly. As a sanity check, the nonzero-origin replay reproduces the actual mined leg output in E1 and E2 and comes within roughly 1 bp in E3.

Suppose the aggregator routed using the zero-origin replay quote and the companion legs filled at quote. Adding the focal leg's missing tokens $D=\widehat Y_{k,q}-Y_k^{\mathrm{actual}}$ back to the trader's actual receipt $R$ gives a reconstructed total quote $\widehat Y_q=R+D$ and an implied route tolerance $\widehat\tau=1-L/(R+D)$. Table~\ref{tab:empirical-notation} summarizes these hatted reconstruction quantities, which require final-token amounts on a consistent fee basis and a one-for-one change in net receipts when the focal output changes.

\begin{table}[tbp]
\caption{Empirical notation for focal legs delivering the final output token. Reconstruction assumes zero-origin quoting, companion execution at quote, and $L = (1-\tau)Y_q$.}
\label{tab:empirical-notation}
\centering\small\renewcommand{\arraystretch}{1.15}\vspace{3pt}
\begin{tabularx}{\textwidth}{>{\raggedright\arraybackslash}p{0.26\textwidth} X}
\textbf{Quantity} & \textbf{Meaning and evidence} \\
\midrule
$R$ & Final output received in the decoded execution \\
$L$ & Decoded terminal minimum output \\
$\widehat Y_{k,q}$ & Focal output from the previous-block zero-origin query \\
$D=\widehat Y_{k,q}-Y_k^{\mathrm{actual}}$ & Output discrepancy relative to that query \\
$\widehat m=D/\widehat Y_{k,q}$ & Quote-denominator focal discrepancy \\
$\widehat Y_q=R+D$ & Reconstructed total, assuming companion legs filled at quote \\
$\widehat\lambda=\widehat Y_{k,q}/\widehat Y_q$ & Reconstructed focal output share \\
$\widehat\tau=1-L/\widehat Y_q$ & Conditional reconstruction of the user's tolerance \\
\end{tabularx}
\vspace{2pt}
\end{table}

Table~\ref{tab:reconstructions} reports three selected historical swaps from the archive (E1 and E2 deliver the final token directly, while in E3 the router unwraps WETH one-for-one into ETH). The final two columns compare (1) the ratio of the focal leg's percentage discrepancy to the implied route tolerance ($\widehat m/\widehat\tau$) and (2) the fraction of the entire route's slippage budget consumed by that leg ($D/(\widehat Y_q-L)$).

\begin{table}[tbp]
\caption{Conditional reconstructions under Table~\ref{tab:empirical-notation}'s assumptions. E1 and E2 use Curve pool \texttt{0xe60b\ldots 4a65} and E3 uses Gyroscope pool \texttt{0xb9d8\ldots 40d7}. We calculate ratios before rounding.}
\label{tab:reconstructions}
\centering\small\renewcommand{\arraystretch}{1.15}\vspace{3pt}
\begin{tabular}{lrrrrr}
\textbf{Case and router} & \textbf{$\widehat\lambda$} & \textbf{$\widehat m$ (bps)} & \textbf{$\widehat\tau$ (bps)} & \textbf{$\widehat m/\widehat\tau$} & \textbf{$D/(\widehat Y_q-L)$} \\
\midrule
E1 $\cdot$ Ethereum / 1inch V6 & 0.852\% & 47.45 & 5.00 & 9.49 & 8.08\% \\
E2 $\cdot$ Ethereum / 1inch V6 & 6.010\% & 49.39 & 10.04 & 4.92 & 29.58\% \\
E3 $\cdot$ Base / OKX & 12.539\% & 69.93 & 49.29 & 1.42 & 17.79\% \\
\end{tabular}
\vspace{2pt}
\end{table}

Case E1 illustrates how dramatic small-leg amplification looks in practice. The focal leg delivered 4,232.569731 USDC against a replay quote of 4,252.749930 USDC, a shortfall of 20.180199 USDC (47.45 bps of its own quote). Adding those missing tokens back to the trader's receipt of 499,255.203235 USDC yields a reconstructed route quote of 499,275.383434 USDC, putting the decoded minimum of 499,025.745481 USDC roughly 5.00 bps below quote.

The $9.49\times$ ratio reflects the two different denominators: 47.45 bps of the small leg's quote versus 5.00 bps of the entire route's quote. Because that leg accounts for just 0.852\% of quoted output, its 20.18 missing USDC represent only 0.4042 bps of the route, or 8.08\% of the reconstructed slippage budget. A severe local percentage shortfall can therefore easily coexist with ample room above the terminal floor. The corresponding token discrepancies are 29.689191 USDT in E2 and roughly 0.000118 WETH in E3.

Algebraically, substituting $\widehat Y_q=R+D$ yields

\[
\widehat\tau-\widehat\lambda\widehat m
=\frac{R-L}{R+D}\ge0
\]

whenever the trader receives at least the specified minimum. Thus $\widehat\lambda\widehat m\le\widehat\tau$ holds automatically by construction. That identity still allows either $\widehat m\le\widehat\tau$ or $\widehat m>\widehat\tau$; we call the latter \emph{leg-level amplification}, and its size depends on both the focal quote and how closely companion legs tracked their quotes.

To test sensitivity to companion execution, suppose companions deviate from quote by $C$, shifting the implied route total to $R+D-C$. Holding the focal quote and observed transfers fixed, larger companion shortfalls raise the inferred route tolerance $\widehat\tau$ and reduce apparent amplification. In Table~\ref{tab:reconstructions}, amplification would disappear only if companions collectively missed 42.84 bps of their own quote in E1, 41.91 bps in E2, or 23.71 bps in E3 (Appendix~\ref{app:sensitivity} derives these thresholds and compares alternative quoting contexts).

Large allocations also appear in the Base data and offer a clean contrast with E1. In one Base swap, the focal leg received 131.864405 of 138.819250 USDC (a reconstructed output share of 95.01\%). Its 70.91 bp leg shortfall translated into 67.37 bps of the whole route, fitting just inside the 70.74 bp reconstructed tolerance. That large leg consumed 95.25\% of the slippage budget with an amplification ratio of just 1.0024 (which a 3.50 bp companion shortfall would eliminate under Appendix~\ref{app:sensitivity}). In contrast, E1 achieved a $9.49\times$ amplification ratio while consuming only 8.08\% of the budget.

We also note the scope of the underlying archive screens. The Ethereum archive draws 900 transactions from 47,977 Curve swaps. Its 899 archived rows contain 68 parallel splits (62 with higher output in the zero-origin query), and six meet the original screening criterion with a decoded minimum. The Base sample spans 600 swaps with 67 same-pair split candidates plus one cross-token Relay trade (68 total), with seven OKX cases meeting the original Base criterion. Because screening conventions differ by chain (Appendix~\ref{app:sources-selection}), applying Table~\ref{tab:empirical-notation} directly to all 13 Base candidates with a matching final token and decoded minimum yields four amplification ratios above one (Appendix~\ref{app:broader-base}). Several swaps share a sender, and these selected cases cannot establish population frequencies, typical losses, or revert probabilities.

\subsection{Severe execution disparities inside composite routes}\label{sec:composite-disparities}

Section~\ref{sec:reconstructions} relies on replayed quotes and assumptions about companion fills. Two further live Base transactions, H1 and H2, let us drop quoting assumptions altogether. Here we observe the public onchain transfer records~\cite{basetxs2026}, though neither the original routing quotes nor a verified terminal minimum. We can therefore ask a narrower, assumption-free question: for the same USDC input inside the exact same swap transaction, how much output did the small focal leg deliver compared with the realized price achieved by its companion legs? Table~\ref{tab:same-tx-prices} pools total companion input and output before taking their ratio, weighting each companion by its actual size. This companion price provides a clean descriptive benchmark (whether those companions could have absorbed \emph{additional} size at the same price is a separate question about their liquidity depth).

\begin{table}[tbp]
\caption{Realized prices in USDC per cbBTC (H1) and USDC per WETH (H2). The companion price divides total companion input by total companion output. For focal price $p_f$ and companion price $p_c$, the equal-input output deficit is $1-p_c/p_f$.}
\label{tab:same-tx-prices}
\centering\small\renewcommand{\arraystretch}{1.15}\vspace{3pt}
\begin{tabular}{lrrrr}
\textbf{Case / focal venue} & \begin{tabular}[b]{@{}r@{}}\textbf{Focal input} \\ \textbf{(USDC)}\end{tabular} & \begin{tabular}[b]{@{}r@{}}\textbf{Focal} \\ \textbf{price}\end{tabular} & \begin{tabular}[b]{@{}r@{}}\textbf{Companion} \\ \textbf{price}\end{tabular} & \begin{tabular}[b]{@{}r@{}}\textbf{Output deficit at} \\ \textbf{companion price}\end{tabular} \\
\midrule
H1 $\cdot$ Uniswap v4 & 2,497.507134 & 85,480.80 & 79,081.81 & 7.49\% \\
H2 $\cdot$ Tessera & 467.270238 & 23,655.19 & 2,699.40 & 88.59\% \\
\end{tabular}
\vspace{2pt}
\end{table}

In H1, a Uniswap v4 leg receives roughly 2.50\% of the swap's USDC input and delivers 7.49\% less cbBTC per unit of input than the companion price implies, equivalent to an 809 bp price premium (Appendix~\ref{app:same-tx} reconciles gross leg output to the user's net receipt).

Case H2 shows a far more extreme disparity on a canonical propAMM. The Tessera leg receives 2.50\% of the swap's total USDC input and 3.79\% of the input allocated to the direct USDC-to-WETH split. At the companions' combined price of 2,699.40 USDC per WETH, its 467.27 USDC would have bought roughly 0.1731 WETH; instead, Tessera delivers just 0.01975 WETH (about 11.41\% of that amount), implying an 88.59\% output deficit and a 776.31\% price premium.

A direct size-matched check confirms that this gap is not an artifact of pooling tiny or huge companions. One companion leg received 466.85 USDC (within 0.09\% of Tessera's input) at 2,699.31 USDC per WETH, yielding the exact same 88.59\% equal-input deficit to two decimal places. Two caveats still apply. First, rerouting Tessera's input to that companion would have doubled its size to 934.12 USDC, whose marginal price we do not observe. Second, WETH is an intermediate asset in a BNKR swap, so expressing the gap in BNKR would require repricing the downstream legs at the changed input.

\subsection{Evidentiary limits}\label{sec:evidentiary-limits}

Each layer of empirical evidence in Sections~\ref{sec:empirical-context} and~\ref{sec:experiments} establishes a distinct claim and stops at a clear boundary. (1) The controlled router tests prove which shortfalls settle or revert on the tested router paths, isolating router-layer checks. (2) Same-state queries establish directly that call context changes quoted prices inside the sampled pools. (3) Measuring a trader's quote-relative shortfall on live swaps requires either observing the aggregator's original quote or adopting reconstruction assumptions like those in Table~\ref{tab:empirical-notation}. (4) Same-transaction comparisons (Table~\ref{tab:same-tx-prices}) require no quoting assumption and directly measure realized price dispersion inside one swap, though inferring net welfare loss still requires knowing what alternative route was feasible at that size.

\section{Summary and Implications for Market Design}\label{sec:summary}

This paper contributes the following core theoretical and empirical findings:

\begin{itemize}

\item \textbf{Stale-flow screening and markout ambiguity (Sections~\ref{sec:pricing} and~\ref{sec:markouts-gaps}):} Screening a fraction $\gamma$ of informed arrivals against stale quotes lowers a venue's break-even half-spread strictly and concavely in $\gamma$, letting active venues undercut passive pools while earning positive expected markouts. Because withholding output after routing also raises measured margins, positive markouts alone cannot distinguish genuine liquidity improvement from split-route extraction.

\item \textbf{Sharp split-route extraction bound (Section~\ref{sec:exec-constraint}):} Under route slippage tolerance $\tau$ and per-leg cap $\theta$, a leg with quoted output share $\lambda$ can miss up to $\min(\tau/\lambda,\theta)$ of its quote when companions fill at quote (and up to $\min(\theta Y_{k,q},\tau Y_q+C)$ in general). Without a binding per-leg floor ($\theta>\tau$), small shares enjoy $1/\lambda$ amplification and can absorb the entire route's slippage allowance, recreating a sandwich attack in effect from inside the swap.

\item \textbf{Optimal venue incentives across pricing regimes (Sections~\ref{sec:loss-leader}--\ref{sec:fixed-shortfall}):} Withholding output raises payoffs for both a pure spoofing engine ($b<0$) and a legitimate market maker with a screening edge ($b>0$). Under adjustable fills, a loss leader uniquely prefers the smallest share $\lambda^*=\tau/\theta$ that captures the full route allowance, whereas a profitable market maker prefers the full order. When a venue fixes a shortfall $d>\tau$ before observing $\tau$, even a profitable venue prefers the interior share $\tau/d$ because larger shares revert the swap.

\item \textbf{Router exposure and onchain evidence (Sections~\ref{sec:empirical-context} and~\ref{sec:experiments}):} Controlled tests across eight deployed-router configurations spanning six major aggregator families on Ethereum and Solana confirm that paths without per-leg checks allow a small leg to consume the entire route tolerance, and live Ethereum split routes in our sample rarely set per-leg minimums. On Ethereum and Base, origin-gated rate providers and quote replays document simulation-dependent pricing with inferred small-leg shortfalls up to 9.5 times the implied route tolerance, while live transfer records show a minority propAMM leg delivering nearly 89\% less output per unit of input than companion venues in the same swap.

\end{itemize}

These results have several concrete implications for router market design.

\paragraph{Router-level defenses and the flexibility trade-off}
Ex-post monitoring alone cannot protect a trade that has already settled; the most direct defense against split-route slippage extraction lives at the router layer. Enforcing a minimum output floor tied to each leg's committed quote (such as $\theta=\tau$) eliminates $1/\lambda$ amplification on every settled swap, even when companion legs outperform. That guarantee comes with a clear trade-off: the router gives up cross-leg flexibility and may reject a split where one leg misses slightly even though other legs would have offset the gap. Pairing per-leg floors with \emph{atomic fallback routing} softens this revert cost by wrapping each leg fill and its check in a reversible sub-call, allowing the router to recover input tokens and route disappointing legs to backup venues whenever alternative liquidity is deep enough.

\paragraph{Evaluating and monitoring active venues beyond raw markouts}
Tight simulated spreads and positive markouts are not sufficient to certify execution quality on programmable venues. Aggregators and analysts need several complementary checks: comparing quote-to-fill gaps conditioned on reference-price moves and quote latency, testing whether shortfalls decline as $\tau/\lambda$ (adjustable hold-up) or hit a fixed-$d$ revert cliff, and probing quotes across call contexts where interfaces permit. Empirical audits must also separate high \emph{posted fees} already priced into quotes from post-routing shortfalls, since remaining slack alone cannot distinguish the two without knowing the trader's original tolerance.

\paragraph{Competition between active and passive liquidity}
Active pricing offers real efficiency gains over passive CFMMs by lowering adverse-selection costs on stale quotes, even as drawing uninformed flow away from passive pools can leave those pools facing more toxic residual order flow (Appendix~\ref{app:residual-flow}). Leaving split routes unprotected distorts this market competition further: aggregate-only router checks subsidize pure spoofing engines that target small slices of large orders, and create opportunistic extraction incentives even for legitimate market makers with a genuine pricing edge. Closing the router-level loophole realigns venue incentives toward competing on actual price improvement rather than post-routing hold-up.

\paragraph{Open questions}
Measuring net trader welfare losses and net operator profits in full market equilibrium remains an important direction for future work. Answering those questions requires jointly modeling how optimizing routers adjust allocations across competing depth schedules, how repeated-game order-flow diversion disciplines venues over time, and what counterfactual routes are feasible at trade size.

\section*{Data, Code, and Notes}
\addcontentsline{toc}{section}{Data, Code, and Notes}

The accompanying research archive~\cite{archive2026} contains the rate-provider case studies, controlled router experiments, production calldata audit, and historical quote replays used in Sections~\ref{sec:empirical-context} and~\ref{sec:experiments}. Appendix~\ref{app:reconstructions} identifies the selected transactions, the broader Base sample, and the reconstruction assumptions. Appendix~\ref{app:same-tx} reconciles H1 and H2 to the public transfer records~\cite{basetxs2026}. Appendix~\ref{app:experimental-scope} describes the controlled router tests, raw user-receipt checks, and live production calldata counts.

Ariah Klages-Mundt is a researcher at FTL Labs, which developed infrastructure including Gyroscope. While that affiliation is relevant context for the Gyroscope case studies, the cloned pools analyzed here are independent third-party deployments whose conduct should not be attributed to the underlying protocol or its developers.

\clearpage
\appendix

\section{Proofs}\label{app:proofs}

\subsection{Proof of Proposition~\ref{prop:break-even}}\label{app:prop1-proof}

Write $p=\alpha(1-\gamma)/(1-\alpha\gamma)$ for the informed share among stale-quote fills. By symmetry, the same $p$ applies on both the buy and sell sides. On a buy, the asset's expected fundamental value is $(1-p)\cdot 1+p(1+v)=1+pv$; on a sell, it is $1-pv$. At the bid and ask in Section~\ref{sec:pricing}, the venue therefore earns $s-pv$ in expectation on either side, yielding the break-even half-spread $s^*(\gamma)=pv$. Differentiating with respect to $\gamma$ gives

\[
\frac{d s^*}{d\gamma}=-\frac{\alpha(1-\alpha)v}{(1-\alpha\gamma)^2}<0,
\qquad
\frac{d^2s^*}{d\gamma^2}=-\frac{2\alpha^2(1-\alpha)v}{(1-\alpha\gamma)^3}<0,
\]

confirming that $s^*$ is strictly decreasing and strictly concave for $\alpha\in(0,1)$ and $v>0$. At $\gamma=1$, only uninformed orders fill at the base quote; because their mass is $1-\alpha>0$, the conditional expectation remains well-defined.

\subsection{Undercutting and residual passive flow}\label{app:residual-flow}

For any $\gamma>0$, we have $s^*(\gamma)<\alpha v=s_0$, so an active venue can quote strictly between its own break-even spread and the passive break-even spread on the original population. Let $s_P$ denote an arbitrary posted passive half-spread. Assuming the remaining flow preserves the within-type markouts from Section~\ref{sec:pricing}, the passive venue earns $s_P-\alpha_{\mathrm{res}}v$ per fill.

To isolate flow-composition spillovers, suppose fractions $f$ of uninformed flow and $g$ of informed flow depart a passive pool whose initial informed share is $\alpha$ (leaving positive volume). The passive pool's residual informed share becomes

\[
\alpha_{\mathrm{res}}
=\frac{\alpha(1-g)}{\alpha(1-g)+(1-\alpha)(1-f)}.
\]

Writing $H=\alpha(1-g)+(1-\alpha)(1-f)>0$, the shift in toxicity is

\[
\alpha_{\mathrm{res}}-\alpha=\frac{\alpha(1-\alpha)(f-g)}{H}.
\]

Thus, at $s_P=s_0$, the passive venue earns a negative expected markout whenever a larger share of uninformed flow leaves than informed flow ($f>g$). For an arbitrary $s_P$, it earns a negative markout precisely when $s_P<\alpha_{\mathrm{res}}v$; conversely, even a quote below the original break-even spread can become profitable if enough informed flow departs ($g>f$). Our static benchmark takes arrivals as given and does not endogenize $f$ or $g$.

\subsection{Boundary cases and the pricing interpretation of the base margin}\label{app:boundary-cases}

We first record the remaining boundary cases for Corollary~\ref{cor:loss-leader-kink}. When $0<\tau<\theta$, setting $b=-\theta$ yields zero payoff across $[0,\tau/\theta]$ and a strictly negative payoff above it, while $b<-\theta$ makes zero allocation the unique optimum. When a binding leg floor holds ($\theta\le\tau$), payoff simplifies to $\Pi(\lambda)=Y_q(b+\theta)\lambda$ on $[0,1]$: a positive slope ($b+\theta>0$) favors the full order, a negative slope ($b+\theta<0$) favors zero allocation, and a zero slope leaves every share tied.

To connect the output-token base margin $b$ to Section~\ref{sec:pricing}'s pricing benchmark, consider a fixed cohort of buy-side base-quote fills whose conditional expected value is $\overline V=1+s^*(\gamma)$. For num\'eraire input $Q_k$, the venue quotes $Y_{k,q}=Q_k/(1+s_q)$ units. Delivering $Y_{k,q}-D_k$ yields expected num\'eraire profit

\[
Q_k-\overline V(Y_{k,q}-D_k)
=Y_{k,q}\big(s_q-s^*(\gamma)\big)+\overline V D_k,
\]

assuming that withholding $D_k$ preserves the cohort's valuation $\overline{V}$. Dividing by $\overline{V} > 0$ converts this payoff into output-token units as in Section~\ref{sec:loss-leader}, with

\[
b=\frac{s_q-s^*(\gamma)}{1+s^*(\gamma)}.
\]

Dividing the expected num\'eraire profit by $Y_{k,q}$ instead yields $s_q-s^*(\gamma)+\overline V m$, the decomposition used in Section~\ref{sec:markouts-gaps}. Notice that for flow known to be uninformed, $\overline V=1$ and $b=s_q$, so a quote below the mixed-flow break-even spread can still earn a positive base margin on purely uninformed flow. If the cohort or its valuation varies with the venue's share or fill quality, the fixed-$b$ comparison no longer pins down the maximizing share.

\subsection{Uncertain tolerances}\label{app:uncertain-tolerances}

Suppose $0<d\le\theta$, $b+d>0$, and the tolerance distribution $F$ is independent of $\lambda$ and $d$. With companion legs filling at quote, the probability of settlement is $1-F((\lambda d)^-)$, where $F(x^-)=\Pr(\tau<x)$. Because this includes any probability mass sitting at $\tau=\lambda d$, concentration at a common default tolerance can create a downward jump in expected payoff immediately above the corresponding share.

Even a continuous tolerance distribution need not yield an interior optimum. For instance, if $\tau$ is uniform on $(0,T)$ with $0<T<1$ and $d<T/2$, expected payoff is $Y_q(b+d)\lambda(1-\lambda d/T)$ on $[0,1]$. Its derivative $Y_q(b+d)(1-2\lambda d/T)$ remains strictly positive throughout, so the venue prefers the entire order in this example.

\section{Quote Reconstruction and Archived Cases}\label{app:reconstructions}

\subsection{Consistent denominators}\label{app:denominators}

For positive actual output $Y_k^{\mathrm{actual}}$, the research archive's discrepancy relative to the mined fill is $m_{\mathrm{act}}=D/Y_k^{\mathrm{actual}}$. Converting that discrepancy to the replay-quote denominator gives

\[
\widehat m=\frac{m_{\mathrm{act}}}{1+m_{\mathrm{act}}}.
\]

For a focal leg delivering the final token directly, writing remaining slack as $\sigma = (R-L)/R$ yields the exact reconstructed route tolerance

\[
\widehat\tau
=1-\frac{L}{R+D}
=\sigma+(1-\sigma)\widehat\lambda\widehat m
\]

under Table~\ref{tab:empirical-notation}'s assumptions. This identity shows why remaining slack generally differs from the trader's original tolerance. On a route with an intermediate output, converting a local discrepancy into missing final tokens additionally requires repricing the downstream swaps.

\subsection{Final-token cases}\label{app:final-token-cases}

\paragraph{E1}
Ethereum transaction \nolinkurl{0xd6b8397b35c413a5b39ae0838dc55f29c168bfd28e4011cba9d2d12cc3fcbd5a} settled in block 25,383,621 on 23 June 2026. The leg received 4,247.875 USDT of the order's 500,000 USDT. The zero-origin query returned 4,252.749930 USDC, while both the nonzero-origin query and the mined trade returned 4,232.569731 USDC. Final output was 499,255.203235 USDC against a minimum of 499,025.745481 USDC.

\paragraph{E2}
Ethereum transaction \nolinkurl{0x79e9b141f88528ed13d3e3e1b082af272f3a6e5896714bb2b71d667fad6be16d} settled in block 25,337,792 on 17 June 2026. The leg received 5,997 USDC of the order's 100,000 USDC. The zero-origin query returned 6,010.626128 USDT, while both the nonzero-origin query and the mined trade returned 5,980.936937 USDT. Final output was 99,982.531433 USDT against a minimum of 99,911.844152 USDT.

\paragraph{E3}
Base transaction \nolinkurl{0xa814cb0aa55572fc84d978593c843002a03b6a07c753648ba0b851b1d80d56ad} settled in block 44,658,123 on 13 April 2026. The Gyroscope leg received 37.4875 USDC of the order's 299.9 USDC. The zero-origin and nonzero-origin queries returned 0.016872633138232531 and 0.016752960955104528 WETH, respectively, and the leg delivered 0.016754634519265341 WETH. Counting WETH and unwrapped ETH one-for-one, final output was 0.134442254084571779 ETH against a minimum of 0.133896986614779589 ETH.

\paragraph{Large Base allocation}
In transaction \nolinkurl{0x9e32e07147deea39774140f109ae53f72479589d8bded4d3c61364678f9dd270} at block 44,727,904, the focal leg received 131.864405 of 138.819250 USDC. The zero-origin query returned 0.056999724878002954 WETH, while both the nonzero-origin query and the mined trade returned 0.056595545813291152 WETH. Final output was 0.059587741405399498 WETH against a minimum of 0.059567563452448177 WETH.

\subsection{Intermediate outputs and other candidates}\label{app:intermediate-cases}

\paragraph{E4}
In Base transaction \nolinkurl{0x5d0a730607524e6145e53e776fab417ef9ccfdd6f6fd2fc8459f6c64d6f0ff72}, the USDC-to-WETH leg fell 70.92 bps short of the replay quote, a difference of about 0.000114 WETH.

\paragraph{E5}
In Base transaction \nolinkurl{0x59a9b9178a2c87fea99d4280e8f68842a6067b52993f154e02f04f7be4216c9d}, the WETH-to-USDC leg fell 70.41 bps short of the replay quote, a difference of 0.374439 USDC. Both E4 and E5 convert those intermediate proceeds onward.

Base Relay transaction \nolinkurl{0x46af674bad75a5236dbab7109e8696fdafe6d5e3cd6e98efe7e93c535547a597} exhibits a 0.113 WETH discrepancy on approximately 60\% of route input value, but the archive lacks a decoded terminal minimum for this trade. We also exclude Ethereum transaction \nolinkurl{0x051d688fa4d328e3313d9f0e6467a56552abfc79b330bf2aca7540a944969fb2}, whose candidate minimum came from a heuristic search of transaction input data.

\subsection{Sources and selection}\label{app:sources-selection}

The archive~\cite{archive2026} documents E1--E5 in \texttt{03-\allowbreak split-\allowbreak route-\allowbreak examples/\allowbreak EXAMPLES.\allowbreak md} and the same-state comparisons in \texttt{RECONCILE\_\allowbreak GATE.\allowbreak md}. The Ethereum sample draw used seed 7; we report counts from the 899 rows in \texttt{eth\_\allowbreak curve\_\allowbreak split\_\allowbreak candidates.\allowbreak csv}. The Base scan yielded 67 same-pair candidates, with the cross-token Relay trade recorded separately, so the seven-pool comparison in Section~\ref{sec:origin-gated} covers all 68 Base cases.

The original archive screens compare a leg discrepancy against an approximate route tolerance. On Ethereum, the screen uses the gap relative to actual output; on Base, it uses the absolute percentage change in the rate provider's output. Each screen adds an input-weighted estimate of the discrepancy to remaining slack and flags cases where the leg measure exceeds that tolerance estimate while the weighted measure falls below it. These screens serve strictly to select candidates for inspection.

The recorded input weights also differ in scope across chains. On Ethereum, the denominator sums inputs for the same token pair; on Base, it sums identified inputs in the focal input token. The 67 Base weights span 9.50\% to 99.65\%. For E3, the archived weight is 12.82\% and the leg's share of full order input is 12.50\%, whereas Table~\ref{tab:reconstructions} uses the reconstructed share of final quoted output (12.539\%).

\subsection{Sensitivity to companion execution and call context}\label{app:sensitivity}

Let $A$ denote actual focal output and $q$ the focal quote under consideration. If companion legs collectively fall short by a fraction $0\le z<1$ of their quoted output, their combined quote must have been $(R-A)/(1-z)$. Holding realized transfers and $L$ fixed yields

\[
\widehat Y_q(z)=q+\frac{R-A}{1-z},\qquad
\widehat\tau(z)=1-\frac{L}{\widehat Y_q(z)}.
\]

For all three cases in Table~\ref{tab:reconstructions}, $R>A$, $L>A$, and $\widehat m=1-A/q>\widehat\tau(0)$, so increasing $z$ raises the inferred tolerance $\widehat\tau(z)$. Solving $\widehat\tau(z^*)=\widehat m$ gives the companion-shortfall threshold at which amplification vanishes:

\[
z^*=1-\frac{(R-A)(1-\widehat m)}{L-A}.
\]

The final column of Table~\ref{tab:sensitivity} reports $z^*$ for the zero-origin reconstruction. The first three numerical columns hold $z=0$ and vary the focal quote $q$ (setting $q=A$ recovers observed remaining slack).

\begin{table}[tbp]
\caption{Implied route tolerances under three quoting assumptions and companion shortfalls at which amplification disappears. All entries are in basis points. The final column uses the companions' own combined quote as its denominator.}
\label{tab:sensitivity}
\centering\small\renewcommand{\arraystretch}{1.15}\vspace{3pt}
\begin{tabular}{lrrrr}
\textbf{Case} & \begin{tabular}[b]{@{}r@{}}\textbf{Zero-origin} \\ \textbf{quote}\end{tabular} & \begin{tabular}[b]{@{}r@{}}\textbf{Nonzero-origin} \\ \textbf{quote}\end{tabular} & \begin{tabular}[b]{@{}r@{}}\textbf{Quote equal} \\ \textbf{to fill}\end{tabular} & \begin{tabular}[b]{@{}r@{}}\textbf{Companion} \\ \textbf{shortfall $z^*$}\end{tabular} \\
\midrule
E1 & 5.000005 & 4.596001 & 4.596001 & 42.84 \\
E2 & 10.036421 & 7.069963 & 7.069963 & 41.91 \\
E3 & 49.291383 & 40.433767 & 40.557745 & 23.71 \\
\end{tabular}
\vspace{2pt}
\end{table}

Taking 5, 10, and 50 bps as illustrative round tolerances for E1, E2, and E3, respectively, the zero-origin estimate sits closest to each proposed value. To check how much companions would need to miss their quotes for the nonzero-origin replay to fit those same round tolerances, note that at a hypothesized tolerance $t$ the implied companion quote is $L/(1-t)-q$; comparing this against $R-A$ implies companion shortfalls of 0.41 bps in E1, 3.12 bps in E2, and 10.97 bps in E3. These exercises vary quoting context and companion execution separately, since neither the original settings nor companion quotes are observed.

\subsection{A broader comparison on Base}\label{app:broader-base}

We join \texttt{base\_\allowbreak gyro\_\allowbreak splits\_\allowbreak decoded.\allowbreak csv}, \texttt{all\_\allowbreak split\_\allowbreak candidates.\allowbreak csv}, and \texttt{leg\_\allowbreak query\_\allowbreak check.\allowbreak json} by transaction hash, requiring a decoded OKX minimum, agreement between the recorded receipt token and the router's destination, and a focal leg delivering that token (including WETH unwrapped one-for-one to ETH). Without conditioning on the original screening flag, these criteria leave 13 candidates. We apply the same focal-output replacement to each row (matching token units still leaves fee treatment and any intervening transfers to be verified case by case).

\begin{table}[tbp]
\caption{Base candidates ordered by reconstructed output share. The hatted quantities use the zero-origin replay. The alternative uses the nonzero-origin replay. Both calculations assume companions fill at quote.}
\label{tab:broader-base}
\centering\small\renewcommand{\arraystretch}{1.15}\vspace{3pt}
\begin{tabular}{lrrrrr}
\begin{tabular}[b]{@{}l@{}}\textbf{Transaction} \\ \textbf{prefix}\end{tabular} & \textbf{$\widehat\lambda$} & \begin{tabular}[b]{@{}r@{}}\textbf{$\widehat m$} \\ \textbf{(bps)}\end{tabular} & \begin{tabular}[b]{@{}r@{}}\textbf{$\widehat\tau$} \\ \textbf{(bps)}\end{tabular} & \begin{tabular}[b]{@{}r@{}}\textbf{Alternative} \\ \textbf{tolerance (bps)}\end{tabular} & \textbf{$\widehat m/\widehat\tau$} \\
\midrule
\texttt{0xa814cb0a} & 12.539\% & 69.93 & 49.29 & 40.43 & 1.4188 \\
\texttt{0x690df103} & 14.334\% & 70.43 & 127.24 & 117.26 & 0.5535 \\
\texttt{0x5864e5c0} & 30.320\% & 70.93 & 872.05 & 852.37 & 0.0813 \\
\texttt{0x922b6dea} & 47.598\% & 70.43 & 44.64 & 11.16 & 1.5775 \\
\texttt{0x8804d24b} & 55.502\% & 73.40 & 337.85 & 299.93 & 0.2173 \\
\texttt{0x3430383b} & 76.601\% & 70.42 & 60.00 & 6.09 & 1.1737 \\
\texttt{0x8ef56b55} & 88.300\% & 70.43 & 200.51 & 139.19 & 0.3512 \\
\texttt{0x2ba7f9c4} & 89.775\% & 70.92 & 431.36 & 370.05 & 0.1644 \\
\texttt{0x98aee124} & 91.048\% & 70.92 & 101.06 & 36.72 & 0.7018 \\
\texttt{0xb58874fb} & 91.803\% & 70.43 & 104.10 & 39.70 & 0.6765 \\
\texttt{0x9e32e071} & 95.012\% & 70.91 & 70.74 & 3.39 & 1.0024 \\
\texttt{0xdd1c1aa6} & 95.256\% & 70.93 & 506.83 & 442.25 & 0.1399 \\
\texttt{0xfa54a555} & 95.774\% & 70.40 & 1052.43 & 991.69 & 0.0669 \\
\end{tabular}
\vspace{2pt}
\end{table}

Across these 13 candidates, the zero-origin implied tolerance lies closer to the nearest positive multiple of 5 bps in eight cases, and closer to the nearest positive multiple of 10 bps in five cases. Because these grids are purely illustrative and depend on the assumed spacing, determining which call context the aggregator used would require evidence on both the tolerance options available on each transaction date and the distribution of companion execution errors.

\FloatBarrier
\section{Same-transaction price comparisons}\label{app:same-tx}

\subsection{H1. USDC to cbBTC}\label{app:h1}

In Base transaction H1 on 24 August 2026, the settlement contract pays 2,497.507134 USDC to the Uniswap v4 Pool Manager and receives 0.02921717 cbBTC~\cite{basetxs2026}. The other six legs receive 97,502.778534 USDC in total and deliver 1.23293556 cbBTC. Gross leg outputs sum to 1.26215273 cbBTC, and a separate transfer of 0.00071261 cbBTC leaves 1.26144012 cbBTC for the user.

Dividing USDC input by cbBTC output yields 85,480.80 on the focal leg versus 79,081.81 on the companions combined. For the same input, the focal leg delivered $1-79{,}081.81/85{,}480.80=7.49\%$ less output than the companion benchmark. While the transfer records establish these realized amounts, decomposing the price gap into fees versus price impact would require additional evidence.

\subsection{H2. USDC to WETH inside a BNKR route}\label{app:h2}

Base transaction H2 on 31 January 2026 converts 18,690.775988 USDC into 19,876,705.512513 BNKR~\cite{basetxs2026}. Within its direct USDC-to-WETH split, the Tessera leg pays 0.0197533910 WETH for 467.270238 USDC. Three companions receive 466.850726, 8,586.670438, and 2,803.541117 USDC and return 0.1729520618, 3.1810006488, and 1.0385331729 WETH, respectively.

The focal leg's effective price is 23,655.19 USDC per WETH versus 2,699.40 on the companions combined, corresponding to a 776.31\% price premium and an 88.59\% equal-input output deficit. Comparing against the first companion alone ($466.850726/0.1729520618\approx 2{,}699.31$ USDC per WETH, whose input is 0.0898\% smaller than the focal input) implies an equal-input deficit of 88.5889\%.

\section{Experimental Scope and Versioning}\label{app:experimental-scope}

\subsection{Settlement decisions and integer amounts}\label{app:settlement-integer}

The router archive~\cite{archive2026} supplies the test harnesses and outputs in \texttt{02-\allowbreak router-\allowbreak fork-\allowbreak tests/\allowbreak }. Its three files in \texttt{results/} (\texttt{results.csv}, \texttt{results\_\allowbreak more.\allowbreak csv}, and \texttt{results\_\allowbreak jupiter.\allowbreak csv}) record 128, 224, and 32 trials, respectively. For reverted trials, we use the attempted shortfall logged by the harness, with a zero actual-output field indicating revert. Comparing reported route shortfalls against $\tau$ on aggregate-only runs (and focal shortfalls against $\theta$ on the per-leg control) reproduces all 384 decisions in Table~\ref{tab:controlled-tests}.

The Ethereum harness measures $Y_q$ in raw integer token units during a full-delivery control run and sets the minimum to $L=Y_q-\lfloor\tau Y_q\rfloor$. Across all 196 settled trials, 189 delivered at least $L$ to the user in raw units. On Augustus v6.2, however, the user's net USDC balance change was consistently one raw unit (\texttt{0.\allowbreak 000001 USDC}) below the matching aggregate-only control across all 18 successful trials, leaving seven boundary trials at $L-1$. For instance, row 11 of \texttt{results\_\allowbreak more.\allowbreak csv} (counting the header as row 1) reports $Y_q=48{,}754.278035$ USDC and $\tau=0.5\%$, giving an integer minimum of 48,510.506645 USDC while the user received 48,510.506644 USDC (rows 39, 67, 95, 151, 179, and 207 show the same one-unit offset).

Inspecting the Augustus v6.2 contract source explains this one-unit offset: \texttt{GenericSwapExactAmountIn.\allowbreak swapExactAmountIn} checks the router's absolute token balance against the minimum before calling \texttt{AugustusFees.\allowbreak \_\allowbreak transferAndLeaveDust}, which intentionally deducts one raw token unit (\texttt{--amount}) to keep the router's ERC-20 balance slot nonzero and save gas on subsequent swaps. Because our test setup clears the router's pre-existing USDC balance to zero before each run, every settled Augustus v6.2 trial transfers one raw unit less than the swap delivered, placing the seven boundary trials at $L-1$.

\subsection{Tested paths}\label{app:tested-paths}

Our Ethereum harnesses invoke custom test executors or callers on 1inch, Kyber V2, OpenOcean, and Augustus v6.2. The 1inch check relies on the executor reporting realized output, the Augustus v5 tests use an administrator role on the fork to whitelist mock adapters, and the Augustus v6.2 harness clears the router's pre-existing USDC balance because its check reads an absolute balance. These tests isolate router-layer checks and do not establish how proprietary production executors handle a given route.

The tested Kyber V2 contract is \nolinkurl{0x6131B5fae19EA4f9D964eAc0408E4408b66337b5}; our experiments exclude \texttt{KSAggregationRouterV3} (\nolinkurl{0x6868d319c8c9a78f7d39dc3602c5c917315132d7}) and Smart Settlement~\cite{kyber2026contracts,kyber2026smart}. On Solana, LiteSVM runs the mainnet Jupiter v6 binary against two mock programs exposing Raydium-style swap entry points, passing zero per-leg minimums on the tested path. We exclude the separate Raydium router due to incomplete source and interface coverage, while CoW Protocol settlement enforces user order limits and falls outside the split-router design tested here.

\subsection{Production action counts}\label{app:production-counts}

We use the action labels in \texttt{results/\allowbreak 0x\_\allowbreak settler\_\allowbreak mainnet\_\allowbreak txs.\allowbreak csv}. The 46 split-leg actions cited in Section~\ref{sec:controlled-tests} comprise 45 rows labeled \texttt{split\_\allowbreak leg\_\allowbreak zero\_\allowbreak floor} and one labeled \texttt{split\_\allowbreak leg\_\allowbreak nonzero\_\allowbreak floor} (a \texttt{DODOV2} action in transaction \texttt{0x66804e76\ldots c0020} with a minimum of 13,543,146,810 against a global minimum of 13,877,544,396 in raw units; the labels alone do not determine that action's economic role).

The transaction-level split flag answers a slightly different question. Two zero-floor actions carry split-leg labels inside transactions without the flag. Among flagged transactions, 47 actions carry a floor field: 43 have zero floors, one is the \texttt{DODOV2} action, and three carry separate terminal labels.

\FloatBarrier
\bibliographystyle{abbrvnat}
\bibliography{references}
\addcontentsline{toc}{section}{References}

\end{document}